\pdfoutput=1
\documentclass[11pt]{article}
\usepackage[letterpaper,margin=1in]{geometry}
\usepackage[T1]{fontenc}
\usepackage{lmodern,microtype}
\usepackage{amsmath,amssymb,amsthm,mathtools}
\usepackage[dvipsnames]{xcolor}
\usepackage{enumitem,graphicx,booktabs,array}
\usepackage{tikz}
\usetikzlibrary{arrows.meta,positioning,calc,decorations.pathreplacing}
\input{after-eth-boxes}
\usepackage{caption}
\usepackage{aliascnt}
\AtBeginDocument{\DeclareFontShape{T1}{lmr}{bx}{sc}{<->ssub*lmr/m/sc}{}}
\usepackage{hyperref}
\usepackage{cleveref}

\definecolor{citationteal}{RGB}{57,112,116}
\hypersetup{colorlinks=true,citecolor=citationteal,linkcolor=black,urlcolor=citationteal,hypertexnames=false,
 pdftitle={A Deterministic 2-Approximation for Feedback Vertex Set in Tournaments},
 pdfauthor={Sounak Modak and Saket Saurabh}}
\setlist{itemsep=3pt,topsep=5pt,parsep=0pt,leftmargin=2em}
\allowdisplaybreaks[1]
\newtheorem{theorem}{Theorem}[section]
\newaliascnt{lemma}{theorem}
\newtheorem{lemma}[lemma]{Lemma}
\aliascntresetthe{lemma}
\newaliascnt{proposition}{theorem}
\newtheorem{proposition}[proposition]{Proposition}
\aliascntresetthe{proposition}
\newaliascnt{corollary}{theorem}
\newtheorem{corollary}[corollary]{Corollary}
\aliascntresetthe{corollary}
\newaliascnt{observation}{theorem}
\newtheorem{observation}[observation]{Observation}
\aliascntresetthe{observation}
\theoremstyle{definition}
\newaliascnt{definition}{theorem}
\newtheorem{definition}[definition]{Definition}
\aliascntresetthe{definition}
\newaliascnt{remark}{theorem}
\newtheorem{remark}[remark]{Remark}
\aliascntresetthe{remark}
\crefname{theorem}{Theorem}{Theorems}
\crefname{lemma}{Lemma}{Lemmas}
\crefname{proposition}{Proposition}{Propositions}
\crefname{corollary}{Corollary}{Corollaries}
\crefname{observation}{Observation}{Observations}
\crefname{definition}{Definition}{Definitions}
\crefname{remark}{Remark}{Remarks}
\crefname{section}{Section}{Sections}
\crefname{figure}{Figure}{Figures}
\crefname{table}{Table}{Tables}
\crefname{equation}{}{}

\newtcolorbox[auto counter,crefname={Algorithm}{Algorithms}]{algobox}[2][]{%
  after eth outline,colframe=AfterETHHighlightLine,
  title={Algorithm~\thetcbcounter\enspace #2},#1}

\newcommand{\OPT}{\operatorname{OPT}}
\newcommand{\eps}{\varepsilon}
\newcommand{\sym}{\mathbin{\triangle}}
\newcommand{\pos}{\operatorname{pos}}
\newcommand{\A}{\mathcal A}                 % the recursive procedure
\newcommand{\F}{\mathcal F_6}               % six-vertex obstructions
\newcommand{\Cuts}{\mathcal C}              % cuts offered at a bar
\newcommand{\Wit}{\mathcal W}               % witness candidates of a short call
\newcommand{\Vint}[2]{V[#1,#2]}             % vertices at positions #1..#2
\newcommand{\Qbot}{Q_{\bot}}
\newcommand{\Qtop}{Q_{\top}}
\newcommand{\cost}{\operatorname{cost}}

\title{A Deterministic $2$-Approximation for\\Feedback Vertex Set in Tournaments}
\author{Sounak Modak\thanks{The Institute of Mathematical Sciences, HBNI, Chennai, India. Email: \texttt{sounakm@imsc.res.in}.}
\and Saket Saurabh\thanks{The Institute of Mathematical Sciences, HBNI, Chennai, India, and University of Bergen, Bergen, Norway. Email: \texttt{saket@imsc.res.in}.}}
\date{}

\begin{document}
\pagenumbering{roman}
\maketitle
\begin{abstract}
We give a deterministic polynomial-time $2$-approximation algorithm for \textsc{Feedback Vertex Set} in tournaments with nonnegative rational vertex weights. Lokshtanov et al.\ [ACM~Trans.\ Algorithms, 2021] obtained this factor with a randomized polynomial-time algorithm and with a deterministic quasipolynomial-time algorithm, and asked whether it can be achieved deterministically in polynomial time. By the recent Vertex Cover hardness result of OpenAI, no polynomial-time $(2-\eps)$-approximation exists for any fixed $\eps>0$ unless $\mathrm{P}=\mathrm{NP}$.
Our result also extends to locally semicomplete digraphs and quasi-transitive digraphs.
\end{abstract}

\clearpage
\pagenumbering{arabic}
% !TeX root = main.tex
\section{Introduction}\label{sec:intro}

One of the simplest approximation algorithms is the greedy algorithm for
{\sc $d$-Hitting Set}. Given a family of sets of size at most $d$, we
seek a smallest set of elements that meets every member of the family.
We greedily choose a maximal collection of pairwise disjoint sets and
return their union. If we choose $q$ sets, their union meets every member
of the family and has size at most $dq$, while every hitting set has
size at least $q$. For every fixed $d\ge2$ and $\eps>0$, a polynomial-time
$(d-\eps)$-approximation would imply $\mathrm{P}=\mathrm{NP}$. This
follows by combining the reduction of Khot and Regev~\cite{KR08} with the
Unique Games theorem in a recent preprint of OpenAI~\cite{UG26}.\footnote{For $d\ge4$, Karthik C.~S. and
Minzer~\cite{KM26} also proved this hardness directly.}

What happens when a graph determines the sets we have to hit? Consider,
for instance, the triangles of a chordal graph. Hitting all of them
leaves a forest, since a shortest cycle in a chordal graph is a triangle.
Although each set has size three, the algorithm of Yannakakis and Gavril~\cite{YG87}
finds a minimum feedback vertex set in polynomial time. A different family of triples
arises in {\sc Cluster Vertex Deletion}. Here we must hit every induced path
on three vertices to leave a disjoint union of cliques. Aprile, Drescher,
Fiorini, and Huynh~\cite{ADFH23cluster} gave a polynomial-time $2$-approximation for this problem.
These examples lead to a question about \emph{implicit {\sc $3$-Hitting Set}}
problems~\cite{FLLSTZ19}. How much can we improve on factor three by using the graph that gives rise to the triples?

We study this question for the directed triangles of a tournament.
A \emph{tournament} has exactly one arc between each pair of distinct vertices.
Every cyclic tournament contains a directed triangle, so a set hits all directed
triangles precisely when deleting it leaves an acyclic tournament. Such a set is
called a \emph{feedback vertex set} (FVS). We consider the weighted problem.
\begin{afterethproblem}{{\sc Feedback Vertex Set in Tournaments}}
{\bf Input.} A tournament $T$ with nonnegative rational vertex weights $w$.\par
{\bf Task.} Find an FVS $S$ of $T$ minimizing $w(S)\coloneqq\sum_{v\in S}w(v)$.
\end{afterethproblem}
We write $\OPT(T,w)$ for the minimum weight of an FVS.

Cai, Deng, and Zang~\cite{CDZ98,CDZ01} gave the first improvement over factor
three in 1998, with a $5/2$-approximation. A natural target was factor
two. Combining Speckenmeyer's reduction from {\sc Vertex Cover}~\cite{Spe89}
with OpenAI's direct hardness result for {\sc Vertex Cover}~\cite{VC26}
shows that for every fixed $\eps>0$, a polynomial-time
$(2-\eps)$-approximation would imply $\mathrm{P}=\mathrm{NP}$.
Following the $7/3$-approximation of Mnich,
Vassilevska Williams, and V\'egh~\cite{MVV16}, Lokshtanov et al.~\cite{LMM+21}
reached factor two by a simple randomized pivot algorithm.

It was the choice of pivot that left a question open. Choosing a pivot
at random gives a polynomial-time algorithm. Trying all eligible pivots at each
level of the recursion preserves factor two, but the running time becomes
quasipolynomial. Lokshtanov et al.\ asked whether a deterministic
algorithm could attain the same guarantee in polynomial time. Recently,
Ghorbani and Mnich~\cite{GM26} and, independently, Li and Wu~\cite{LW26}
came arbitrarily close, obtaining factor $2+\eps$ for every fixed $\eps>0$.
The known guarantees are summarized in \cref{tab:fvst-history}. In this paper we obtain factor two.

\begin{theorem}\label{thm:main}
There is a deterministic algorithm that, given a tournament $T$ with
nonnegative rational vertex weights $w$, returns a feedback vertex set
$S$ satisfying $w(S)\le 2\OPT(T,w)$. Its running time is polynomial in
$|V(T)|$ and the total binary encoding length of the weights.
\end{theorem}

Combining \cref{thm:main} with Modak's reductions~\cite{Mod26}, we obtain a deterministic polynomial-time $2$-approximation for weighted {\sc Directed Feedback Vertex Set} on locally semicomplete digraphs and on quasi-transitive digraphs (\cref{cor:larger-classes}).

\begin{table}[htb]
\centering\small
\caption{Approximation algorithms for weighted {\sc Feedback Vertex Set in
Tournaments}. In the $(2+\eps)$ bounds, $\eps>0$ is fixed.}
\label{tab:fvst-history}
\begin{tabular}{@{}llcl@{}}
\toprule
Year & Work & Factor & Algorithm and running time\\
\midrule
1998 & Cai et al.~\cite{CDZ98} & $5/2$ & Deterministic polynomial\\
2016 & Mnich et al.~\cite{MVV16} & $7/3$ & Deterministic polynomial\\
2020 & Lokshtanov et al.~\cite{LMM+21} & $2$ & Randomized polynomial\\
     & & $2$ & Deterministic quasipolynomial\\
2023 & Aprile et al.~\cite{ADFH23} & $7/3$ & Deterministic polynomial\\
2026 & Ghorbani and Mnich~\cite{GM26q} & $9/4$ & Deterministic polynomial\\
2026 & Ghorbani and Mnich~\cite{GM26} & $2+\eps$ & Deterministic polynomial\\
2026 & Li and Wu~\cite{LW26} & $2+\eps$ & Deterministic polynomial\\
\midrule
 & {\bf This paper} & $\mathbf{2}$ & {\bf Deterministic polynomial}\\
\bottomrule
\end{tabular}
\end{table}

\subsection{Our approach}
Consider the unweighted problem and fix a feedback vertex set $H$. A
\emph{witness} of an arc is a vertex that forms a directed triangle with it.
Let $d$ be the largest number of witnesses of any arc. We take a maximal
matching among the arcs with at least $d/2$ witnesses. If $H$ meets every
matched arc, we can delete both ends of each such arc and recurse. We delete
at most two vertices for each vertex of $H$ removed, and every remaining arc
has fewer than $d/2$ witnesses. Otherwise $H$ misses both ends of a matched
arc and must contain every one of its witnesses.

The algorithm does not know which arc $H$ misses. We sort the vertices by
decreasing outdegree and show that every directed triangle spans $\mathcal{O}(d)$
positions. We place regularly spaced bars along this order and cut at the
odd bars in one run and the even bars in the other. In one run the missed
arc and all its witnesses stay together in a single piece. We recursively
solve the small tournaments between pairs of consecutive cuts and combine
their solutions by dynamic programming. In the piece containing the missed
arc, deleting a set close to its witnesses brings the solution sufficiently far
below twice the size of $H$ in that piece to offset the excess deletions at the cuts.

\paragraph{Organization.}
\Cref{sec:overview} gives an informal overview, and \cref{sec:prelim} fixes
notation. \Cref{sec:structure} proves the properties of the degree order.
\Cref{sec:recursive} describes the algorithm and proves feasibility.
\Cref{sec:approx,sec:time} establish the approximation guarantee and the
polynomial running time, respectively. \Cref{sec:weighted} treats vertex
weights and completes the proof of \cref{thm:main}.

\section{Overview}\label{sec:overview}
This section describes the unweighted algorithm informally. Exact definitions and proofs follow in \cref{sec:structure,sec:recursive,sec:approx,sec:time}.

\paragraph{Preprocessing.}
Suppose six vertices induce a tournament with no transitive subtournament on four vertices. Every feedback vertex set contains at least three of the six, since leaving four would leave a directed cycle. We delete all six vertices and repeat until every six remaining vertices contain a transitive four. The deleted groups are disjoint, so this step deletes at most twice as many vertices as any feedback vertex set contains in those groups. Every induced subtournament of the remaining tournament inherits the six-vertex property. We will use it to bound the number of witness sets and cuts that the algorithm tries.

Now consider a recursive call on a cyclic tournament $U$ with $n$ vertices. Fix any FVS $H$ of $U$. The algorithm computes its candidates without knowing $H$. We call $2|H|$ the \emph{budget} for this call and show that at least one candidate has size at most $2|H|$.

\paragraph{Witnesses and two alternatives.}
For an arc $u\to v$, its \emph{witnesses} are the vertices $x$ with $v\to x\to u$, that is, the vertices completing $u\to v$ to a directed triangle. Let $d\ge1$ be the largest number of witnesses of an arc of $U$. Mark every arc with at least $d/2$ witnesses and let $M$ be a maximal matching among the marked arcs.
\begin{itemize}
\item If $H$ meets every arc of $M$, then deleting both ends of every arc of $M$ costs $|V(M)|\le2|H\cap V(M)|$, which is within budget. By maximality of $M$ no marked arc survives, so the witness bound of the remaining tournament is less than $d/2$, and we recurse.
\item Otherwise some arc $e=u\to v$ of $M$ has both ends outside $H$. Then every witness of $e$ belongs to $H$: the witness set $Z_e$ is a set of at least $d/2$ vertices of $H$ that is \emph{determined by a single arc}.
\end{itemize}
The algorithm cannot tell which alternative holds, so it prepares a candidate solution for each and returns the smallest candidate. The first alternative needs only the candidate just described. All the work goes into the second.

\paragraph{Short tournaments.}
Suppose first that $n\le434d$; we call such a tournament \emph{short}. If we knew $Z_e$, we would delete it and recurse. This costs $|Z_e|$ although the budget released is $2|Z_e|$, so we would end up $|Z_e|\ge d/2$ below the budget. We do not know $e$, and trying the witness sets of all marked arcs would create too many recursive calls. Instead we choose greedily a family $\Wit$ of witness sets of marked arcs such that every witness set of a marked arc differs from some member of $\Wit$ in at most $d/8$ vertices, and we try the members of $\Wit$ only. Deleting a set $C$ with $|C\sym Z_e|\le d/8$ in place of $Z_e$ still leaves us
\[
 |Z_e|-|C\sym Z_e|\ \ge\ \frac d2-\frac d8=\frac{3d}8
\]
below the budget. We refer to this quantity as the \emph{saving}. Because the tournament is short, the members of $\Wit$ are sets with pairwise large symmetric difference relative to the size of the ground set, and a packing argument shows that $|\Wit|$ is bounded by an absolute constant.

\paragraph{Long tournaments and the degree order.}
Now suppose that $n>434d$. We cut $U$ into pieces of at most $217d$ vertices. To apply the short-call argument, we need one piece to contain $e$ and all its witnesses and to be short with respect to its own witness bound. Sort the vertices by decreasing outdegree. If every arc lies in at most $d$ directed triangles, then few vertices can have nearly equal outdegrees, and the outdegrees of the two ends of a backward arc are nearly equal. Consequently every backward arc spans at most $\ell=7d$ positions (\cref{lem:order}), and every directed triangle spans at most $2\ell$ positions (\cref{lem:triangle-span}). In particular $e$ and all its witnesses lie within $2\ell$ positions of $u$. The tournament thus looks transitive at every scale larger than $d$, and all the difficulty is local.

\paragraph{Cuts and pivots.}
Place a \emph{bar} after every $K=10\ell$ vertices of the order. The simplest way to cut at a bar is to take the vertices before the bar as the left side. To make all arcs across the cut point from left to right, compute a maximal matching among the arcs that return from the right side to the left side and delete its ends. This \emph{prefix cut} stays within budget if $H$ meets every arc of the matching, which need not be the case. Here we use the pivot idea of~\cite{LMM+21}. Let $q$ be a vertex outside $H$ and cut $U$ into the in-neighborhood of $q$ on the left and the rest on the right. An arc $y\to x$ returning across this cut closes a directed triangle $q\to y\to x\to q$, so $H$ must contain $x$ or $y$. Hence the \emph{pivot cut} of a vertex outside $H$ stays within budget. We take pivots from the window of $\ell$ vertices immediately after the bar. If $H$ misses a vertex of the window, the pivot cut of that vertex is good. If $H$ contains the whole window, the prefix cut is good, because every arc returning across it is a backward arc and therefore has its tail in the window. Finally, since backward arcs are short, the in-neighborhood of a pivot agrees with the prefix except within $2\ell$ positions of the bar. A pivot cut is therefore a prefix cut that has been perturbed near its bar, and cuts at different bars do not interfere with each other.

\paragraph{Odd and even bars.}
A cut may separate $u$, $v$, and the witnesses of $e$ from one another, or delete some of them, and then the saving is lost. Let $p$ be the position of $u$. The cut geometry in \cref{lem:cut-shape} shows that only a bar in $[p-5\ell,p+4\ell)$ can do this. This interval has width $9\ell$, while consecutive bars are $10\ell$ positions apart. Hence at most one bar can interfere. We therefore run the cutting procedure twice, once using only the odd-numbered bars and once using only the even-numbered bars. One of the two runs does not use the dangerous bar, and in that run $e$ and $Z_e$ lie in a single piece, whatever cuts are chosen. Let $B$ be the piece containing $e$ and $Z_e$, and put $d_B\coloneqq d(U[B])$. Since all witnesses of $e$ survive in $B$, we have $d/2\le |Z_e|\le d_B\le d$. Thus $|B|\le 217d\le 434d_B$, so $U[B]$ is short and $e$ is still marked in it. Its recursive solution has size at most $2|H\cap B|-3d/8$.

\paragraph{Keeping the number of cuts small.}
Offering all $\ell$ pivot cuts at every bar would again create too many recursive calls. As for witness sets, we keep only a subfamily of the pivots such that the in-neighborhood of every pivot of the window differs from that of a kept pivot in at most $\delta=d^2/n$ vertices. Replacing a pivot cut by its representative can add at most $\delta$ arcs to the matching that are not met by $H$, hence an excess of at most $2\delta$ over the budget. There are at most $n/K$ bars, so the total excess of a run is at most $d/35$, far less than the saving. The same packing argument as before shows that the number of kept pivots is polynomial in $n/d$.

\paragraph{Dynamic programming.}
Which cut is good at a bar depends on $H$. For every pair of cuts at consecutive bars of a run, we recursively solve the piece between them. We then select one cut at each bar using these computed solutions. A left-to-right dynamic program whose state is the cut chosen at the current bar therefore finds the cheapest combination of cuts and recursively computed solutions for the pieces, and this combination is at least as good as the one used in the analysis.

\paragraph{Running time.}
A call on a tournament with $n$ vertices and witness bound $d$ makes one recursive call for the matching candidate, in which the witness bound drops below $d/2$. A short call makes $\mathcal{O}(1)$ further calls, each on at most $(1-1/868)n$ vertices. A long call makes $(n/d)^{\mathcal{O}(1)}$ further calls, each on at most $217d$ vertices, which is less than half of the input. Induction with the potential $n^p(d+1)$, for a sufficiently large constant $p$, bounds the total running time. The bounds on the number of candidates use the six-vertex property established by preprocessing. In tournaments with this property, the in-neighborhoods have bounded VC-dimension (\cref{sec:vc}). Chudnovsky et al.~\cite{CKLST18} studied this connection between forbidden subtournaments and VC-dimension. Haussler's packing lemma~\cite{Hau95} then bounds the number of representative witness sets in a short call and the number of pivot cuts at each bar in a long call.

\section{Preliminaries}\label{sec:prelim}

\paragraph{Tournaments.}
All tournaments are finite, and a tournament may have no vertices. We write $u\to v$ for the arc from $u$ to $v$. For a tournament $U$ and a set $S$ of vertices, $U[S]$ denotes the subtournament induced by $S\cap V(U)$, and $U-S=U[V(U)\setminus S]$. The in- and out-neighborhoods of a vertex $v$ are $N^-_U(v)=\{x:x\to v\}$ and $N^+_U(v)=\{x:v\to x\}$, and $d^+_U(v)=|N^+_U(v)|$ is its outdegree. We write $A\sym B=(A\setminus B)\cup(B\setminus A)$ for the symmetric difference of two sets.

A tournament is \emph{transitive} if its vertices can be ordered so that every arc points from an earlier vertex to a later one, and \emph{cyclic} otherwise. A \emph{directed triangle} consists of three vertices $x,y,z$ with $x\to y\to z\to x$. The following are equivalent for a tournament $U$: it is acyclic; it is transitive; it contains no directed triangle. Indeed, if there is no directed triangle, then $x\to y$ and $y\to z$ imply $x\to z$, so the arc relation is a strict linear order.

\paragraph{Feedback vertex sets.}
By the equivalence above, a set $H\subseteq V(U)$ is a feedback vertex set (FVS) of $U$ if and only if it contains a vertex of every directed triangle of $U$. We use the following consequence without further mention: if $H$ is an FVS of $U$ and $S\subseteq V(U)$, then $H\cap S$ is an FVS of $U[S]$.

\paragraph{Matchings.}
A \emph{matching} is a set $M$ of arcs no two of which share a vertex, and $V(M)$ denotes the set of ends of its arcs, so $|V(M)|=2|M|$. A matching $M$ contained in a set $E$ of arcs is \emph{maximal in $E$} if every arc of $E$ has an end in $V(M)$. A set of vertices \emph{meets} an arc if it contains at least one of its ends. If $H$ meets every arc of a matching $M$, then $|V(M)|=2|M|\le2|H\cap V(M)|$. Thus deleting $V(M)$ removes every arc of $E$ whenever $M$ is maximal in $E$.

\paragraph{Determinism.}
We fix a total order on the vertices of the input tournament. All choices and ties are resolved by this order and by the lexicographic order it induces on tuples of vertices. In particular, ``the maximal matching in $E$'' always means the one obtained by scanning the arcs of $E$ in lexicographic order and adding an arc whenever both its ends are still unmatched. All our procedures are therefore deterministic.

\section{Witnesses and the degree order}\label{sec:structure}

This section collects the structural facts about a single tournament on which the algorithm relies: a feedback vertex set that avoids both ends of an arc contains all witnesses of the arc, and sorting the vertices by decreasing outdegree places every directed triangle within a short interval.

\subsection{Witnesses}
Let $U$ be a tournament. For an arc $u\to v$ of $U$ define
\begin{equation}\label{eq:witness}
 Z_{uv}=\{x:v\to x\to u\}=N^-_U(u)\setminus N^-_U(v)
 \qquad\text{and}\qquad
 B_{uv}=\{x:u\to x\to v\}.
\end{equation}
The vertices of $Z_{uv}$ are the \emph{witnesses} of the arc $u\to v$. They are exactly the vertices that form a directed triangle with $u$ and $v$, so $|Z_{uv}|$ is the number of directed triangles containing the arc. For an arc $e=u\to v$ we also write $Z_e$ for $Z_{uv}$. The \emph{witness bound} of $U$ is
\[
 d(U)=\max_{u\to v}|Z_{uv}|,
\]
where the maximum over an empty set of arcs is zero. Thus $d(U)=0$ if and only if $U$ is transitive.

Witness sets depend on the ambient tournament: for $S\subseteq V(U)$ with $u,v\in S$, the witness set of $u\to v$ in $U[S]$ is $Z_{uv}\cap S$. We record two consequences.

\begin{observation}\label{obs:monotone}
Let $S\subseteq V(U)$. Then $d(U[S])\le d(U)$. Moreover, if $u\to v$ is an arc with $\{u,v\}\cup Z_{uv}\subseteq S$, then the witness set of $u\to v$ in $U[S]$ equals $Z_{uv}$.
\end{observation}

\begin{lemma}\label{lem:forced}
Let $H$ be an FVS of $U$ and let $u\to v$ be an arc with $u,v\notin H$. Then $Z_{uv}\subseteq H$.
\end{lemma}
\begin{proof}
Every $x\in Z_{uv}$ forms a directed triangle with $u$ and $v$. Since $H$ contains a vertex of this triangle and avoids $u$ and $v$, it contains $x$.
\end{proof}

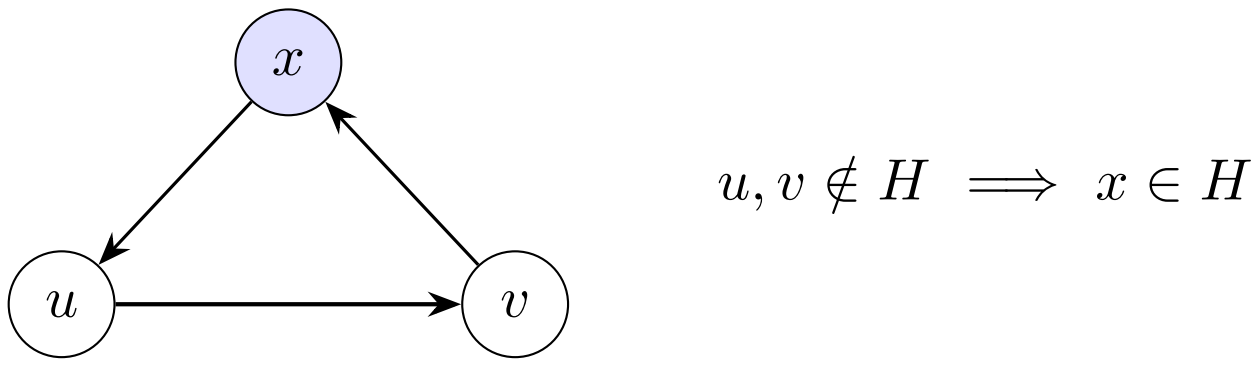
\begin{figure}[htbp]
\centering
\begin{tikzpicture}[
  vertex/.style={circle,draw,minimum size=7mm,inner sep=0pt},
  arc/.style={-{Stealth[length=2.2mm]},semithick}
]
  \node[vertex] (u) at (0,0) {$u$};
  \node[vertex] (v) at (3,0) {$v$};
  \node[vertex,fill=blue!12] (x) at (1.5,1.6) {$x$};
  \draw[arc,thick] (u) -- (v);
  \draw[arc] (v) -- (x);
  \draw[arc] (x) -- (u);
  \node[anchor=west] at (4.2,0.8) {$u,v\notin H\ \Longrightarrow\ x\in H$};
\end{tikzpicture}
\caption{A witness $x$ of the arc $u\to v$. Every feedback vertex set $H$ that avoids $u$ and $v$ contains $x$.}
\label{fig:witness}
\end{figure}

\subsection{The score identity}
The next identity compares the outdegrees of the two ends of an arc.

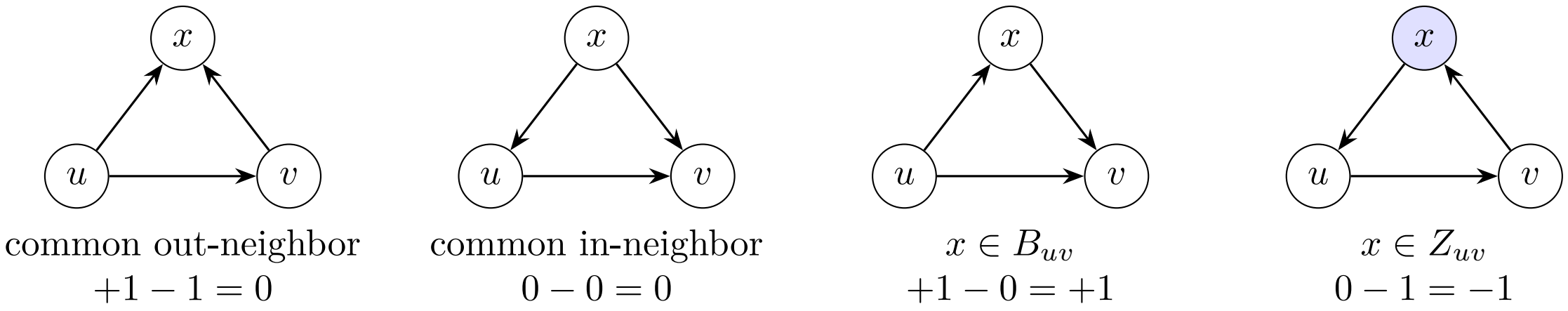
\begin{figure}[htbp]
\centering
\begin{tikzpicture}[
  vertex/.style={circle,draw,minimum size=6mm,inner sep=0pt,font=\small},
  arc/.style={-{Stealth[length=2mm]},semithick},
  explanation/.style={align=center,font=\small}
]
  \foreach \k/\xa/\xb/\lab/\fillc in {
     0/out/out/{common out-neighbor\\$+1-1=0$}/white,
     1/in/in/{common in-neighbor\\$0-0=0$}/white,
     2/out/in/{$x\in B_{uv}$\\$+1-0=+1$}/white,
     3/in/out/{$x\in Z_{uv}$\\$0-1=-1$}/blue!12}{
    \begin{scope}[xshift=\k*3.9cm]
      \node[vertex] (u) at (0,0) {$u$};
      \node[vertex] (v) at (2,0) {$v$};
      \node[vertex,fill=\fillc] (x) at (1,1.3) {$x$};
      \draw[arc] (u) -- (v);
      \ifnum\k=0 \draw[arc] (u) -- (x); \draw[arc] (v) -- (x);\fi
      \ifnum\k=1 \draw[arc] (x) -- (u); \draw[arc] (x) -- (v);\fi
      \ifnum\k=2 \draw[arc] (u) -- (x); \draw[arc] (x) -- (v);\fi
      \ifnum\k=3 \draw[arc] (x) -- (u); \draw[arc] (v) -- (x);\fi
      \node[explanation] at (1,-0.85) {\lab};
    \end{scope}}
\end{tikzpicture}
\caption{The four possible positions of a vertex $x$ relative to an arc $u\to v$, with the contribution of $x$ to $d^+_U(u)-d^+_U(v)$. The arc $u\to v$ itself contributes a further $+1$.}
\label{fig:degree-contributions}
\end{figure}

\begin{lemma}\label{lem:score}
For every arc $u\to v$ of a tournament $U$,
\begin{equation}\label{eq:score}
 d^+_U(u)-d^+_U(v)=1+|B_{uv}|-|Z_{uv}|.
\end{equation}
\end{lemma}
\begin{proof}
The vertex $v$ is an out-neighbor of $u$, while $u$ is not an out-neighbor of $v$. Every other vertex $x$ is of exactly one of four types, shown in \cref{fig:degree-contributions}: a common out-neighbor of $u$ and $v$, a common in-neighbor, a vertex of $B_{uv}$, or a vertex of $Z_{uv}$. Let $C$ be the set of common out-neighbors. The out-neighbors of $u$ are $v$ and the vertices of $C\cup B_{uv}$; the out-neighbors of $v$ are the vertices of $C\cup Z_{uv}$. Hence
\[
 d^+_U(u)=1+|C|+|B_{uv}|
 \qquad\text{and}\qquad
 d^+_U(v)=|C|+|Z_{uv}|,
\]
and subtracting gives~\eqref{eq:score}.
\end{proof}

\subsection{Backward arcs are short}
We now show that a tournament with small witness bound is close to transitive in a strong, local sense. The first step bounds the number of vertices whose outdegrees are nearly equal.

\begin{lemma}\label{lem:degreeinterval}
Let $U$ be a tournament and let $d\ge1$ be an integer with $d(U)\le d$. Let $S\subseteq V(U)$ be such that
\[
 \bigl|d^+_U(u)-d^+_U(v)\bigr|\le d
 \qquad\text{for all }u,v\in S.
\]
Then $|S|\le7d-1$. Note that outdegrees are taken in $U$, not in $U[S]$.
\end{lemma}
\begin{proof}
Write $s=|S|$. The claim is trivial for $s\le2$, so let $s\ge3$. We count the three-element subsets of $S$ in two groups; each such subset induces either a transitive tournament or a directed triangle.

Consider an arc $u\to v$ with $u,v\in S$. By \cref{lem:score} and the assumptions,
\begin{equation}\label{eq:between}
 |B_{uv}|=d^+_U(u)-d^+_U(v)-1+|Z_{uv}|\le d-1+d=2d-1.
\end{equation}
A transitive triple in $S$ has a unique source $u$, a unique sink $v$, and a third vertex $x$ with $u\to x\to v$; thus $x\in B_{uv}$. Charging the triple to the arc $u\to v$, we see from~\eqref{eq:between} that every arc with both ends in $S$ is charged at most $2d-1$ times. Hence $S$ contains at most $(2d-1)\binom s2$ transitive triples.

Next, sum over the $\binom s2$ arcs with both ends in $S$ the number of directed triangles that contain the arc. Every term is at most $d$, and every directed triangle contained in $S$ is counted three times. Hence $S$ contains at most $\frac d3\binom s2$ directed triangles.

Altogether,
\[
 \binom s3\le\Bigl(2d-1+\frac d3\Bigr)\binom s2 .
\]
Dividing by $\binom s2$ gives $\frac{s-2}{3}\le\frac{7d}{3}-1$, that is, $s\le7d-1$.
\end{proof}

Now let $U$ be a tournament on $m$ vertices. A \emph{degree order} of $U$ is an ordering $v_1,\dots,v_m$ of its vertices with
\begin{equation}\label{eq:order}
 d^+_U(v_1)\ge d^+_U(v_2)\ge\cdots\ge d^+_U(v_m).
\end{equation}
With respect to an ordering $v_1,\dots,v_m$, the \emph{position} of $v_i$ is $\pos(v_i)=i$; an arc $v_i\to v_j$ is \emph{forward} if $i<j$ and \emph{backward} if $i>j$; and the \emph{span} of a set of vertices is the difference between the largest and the smallest position of its elements. In a transitive tournament the degree order is unique and has no backward arcs.

\begin{lemma}\label{lem:order}
Let $U$ be a tournament and let $d\ge1$ be an integer with $d(U)\le d$. In every degree order of $U$, every backward arc has span at most $7d-2$.
\end{lemma}
\begin{proof}
Let $v_j\to v_i$ be a backward arc, so $i<j$ and $d^+_U(v_i)\ge d^+_U(v_j)$ by~\eqref{eq:order}. Applying \cref{lem:score} to the arc $v_j\to v_i$ gives
\[
 0\le d^+_U(v_i)-d^+_U(v_j)=|Z_{v_jv_i}|-|B_{v_jv_i}|-1\le d-1 .
\]
Let $S=\{v_i,v_{i+1},\dots,v_j\}$. By~\eqref{eq:order}, the outdegree of every vertex of $S$ lies between $d^+_U(v_j)$ and $d^+_U(v_i)$, so the outdegrees of any two vertices of $S$ differ by at most $d-1$. \Cref{lem:degreeinterval} yields $j-i+1=|S|\le7d-1$.
\end{proof}

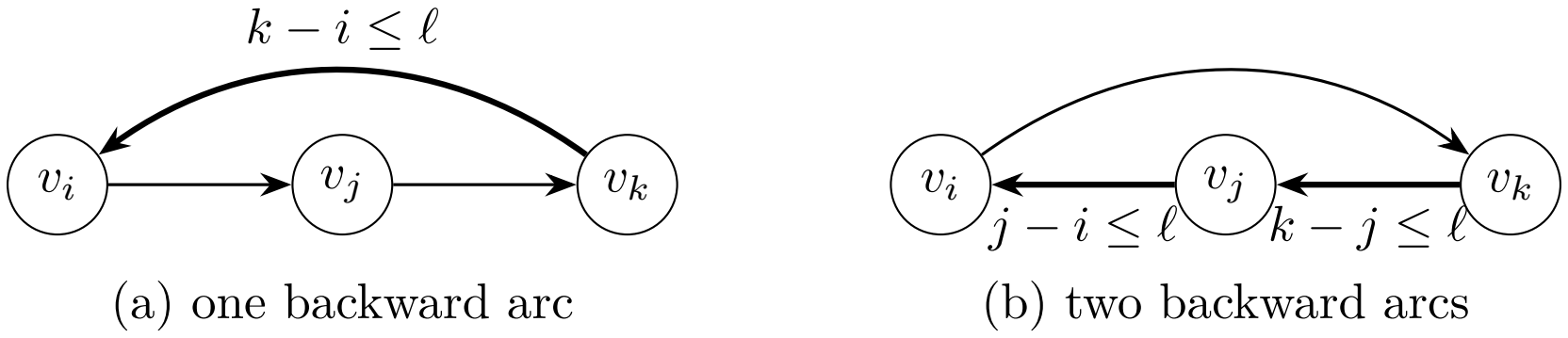
\begin{figure}[htbp]
\centering
\begin{tikzpicture}[
  vertex/.style={circle,draw,minimum size=7mm,inner sep=1pt},
  arc/.style={-{Stealth[length=2.2mm]},semithick},
  backward/.style={arc,very thick},
  every node/.style={font=\small}
]
  \node[vertex] (i) at (0,0) {$v_i$};
  \node[vertex] (j) at (2,0) {$v_j$};
  \node[vertex] (k) at (4,0) {$v_k$};
  \draw[arc] (i) -- (j);
  \draw[arc] (j) -- (k);
  \draw[backward] (k) to[bend right=36] node[midway,above] {$k-i\le\ell$} (i);
  \node at (2,-0.85) {(a) one backward arc};

  \begin{scope}[xshift=6.2cm]
    \node[vertex] (i2) at (0,0) {$v_i$};
    \node[vertex] (j2) at (2,0) {$v_j$};
    \node[vertex] (k2) at (4,0) {$v_k$};
    \draw[arc] (i2) to[bend left=36] (k2);
    \draw[backward] (j2) -- node[midway,below] {$j-i\le\ell$} (i2);
    \draw[backward] (k2) -- node[midway,below] {$k-j\le\ell$} (j2);
    \node at (2,-0.85) {(b) two backward arcs};
  \end{scope}
\end{tikzpicture}
\caption{A directed triangle on positions $i<j<k$. Backward arcs are drawn thick. In (a) a single backward arc spans the triangle; in (b) the spans of the two backward arcs add up to $k-i$.}
\label{fig:triangle-span}
\end{figure}

\begin{lemma}\label{lem:triangle-span}
Let $v_1,\dots,v_m$ be an ordering of the vertices of a tournament in which every backward arc has span at most $\ell$. Then every directed triangle has span at most $2\ell$.
\end{lemma}
\begin{proof}
Let $v_i,v_j,v_k$ with $i<j<k$ form a directed triangle, and consider the arc between $v_i$ and $v_k$; see \cref{fig:triangle-span}. If it is $v_k\to v_i$, it is a backward arc and $k-i\le\ell$. Otherwise it is $v_i\to v_k$, and the triangle is $v_i\to v_k\to v_j\to v_i$. Then $v_k\to v_j$ and $v_j\to v_i$ are backward arcs, so $k-i=(k-j)+(j-i)\le2\ell$.
\end{proof}

For later reference we combine the last two lemmas in the form in which they are used.

\begin{corollary}\label{cor:local}
Let $U$ be a cyclic tournament, let $d=d(U)$ and $\ell=7d$, and fix a degree order of $U$.
\begin{enumerate}[label=\textup{(\roman*)}]
\item\label{it:local-arc} Every backward arc has span at most $\ell$.
\item\label{it:local-tri} Every directed triangle has span at most $2\ell$.
\item\label{it:local-group} If $u\to v$ is an arc with at least one witness, then every vertex of $\{u,v\}\cup Z_{uv}$ has its position between $\pos(u)-2\ell$ and $\pos(u)+2\ell$.
\end{enumerate}
\end{corollary}
\begin{proof}
Part~\ref{it:local-arc} is \cref{lem:order}, and part~\ref{it:local-tri} follows from it by \cref{lem:triangle-span}. For part~\ref{it:local-group}, every $x\in Z_{uv}$ forms a directed triangle with $u$ and $v$, so by~\ref{it:local-tri} the positions of $x$ and of $v$ differ from $\pos(u)$ by at most $2\ell$.
\end{proof}

\section{The algorithm}\label{sec:recursive}
The unweighted algorithm has two parts: a preprocessing step that removes certain six-vertex subtournaments, and a recursive procedure $\A$ that is applied to the remaining tournament. This section defines both and proves that the output is a feedback vertex set. The approximation guarantee and the running time are analyzed in \cref{sec:approx,sec:time}.

\subsection{Preprocessing}\label{sec:preprocess}
Let $\F$ be the family of all six-vertex tournaments that contain no transitive subtournament on four vertices. Since deleting two vertices from a six-vertex tournament leaves four, these are exactly the six-vertex tournaments in which every FVS has at least three vertices. The family $\F$ is not empty; an explicit member is given in \cref{sec:vc}. A tournament is \emph{$\F$-free} if none of its induced subtournaments belongs to $\F$.

\paragraph{The reduction.}
Given a tournament $T$, set $F_0=\varnothing$ and $U=T$. While some six-element set $W\subseteq V(U)$ induces a member of $\F$, add $W$ to $F_0$ and delete $W$ from $U$. Return $(F_0,U)$.

\begin{proposition}\label{prop:preprocess}
The reduction runs in polynomial time and returns a set $F_0\subseteq V(T)$ and an $\F$-free tournament $U=T-F_0$ such that
\begin{equation}\label{eq:preprocess}
 |F_0|\le2|H\cap F_0|\qquad\text{for every FVS $H$ of $T$.}
\end{equation}
Consequently, if $F$ is an FVS of $U$ with $|F|\le2|H'|$ for every FVS $H'$ of $U$, then $F_0\cup F$ is an FVS of $T$ with $|F_0\cup F|\le2|H|$ for every FVS $H$ of $T$.
\end{proposition}
\begin{proof}
There are at most $|V(T)|/6$ iterations, and one iteration examines $\mathcal{O}(|V(T)|^6)$ six-element sets, each in constant time. When the loop stops, $U$ is $\F$-free. The deleted sets $W$ are pairwise disjoint, and for each of them $H\cap W$ is an FVS of $T[W]\in\F$, so $|H\cap W|\ge3=|W|/2$. Summing over the deleted sets gives~\eqref{eq:preprocess}.

For the last statement, let $H$ be an FVS of $T$. Then $H\setminus F_0$ is an FVS of $U$, so $|F|\le2|H\setminus F_0|$, and adding~\eqref{eq:preprocess} gives $|F_0\cup F|\le2|H|$. Finally $T-(F_0\cup F)=U-F$ is acyclic.
\end{proof}

Every induced subtournament of an $\F$-free tournament is $\F$-free, so all tournaments arising in the recursion below are $\F$-free. This property is used only to bound the running time; the correctness of the procedure $\A$ and its approximation guarantee hold for arbitrary tournaments.

\subsection{The recursive procedure}\label{sec:procedure}
The procedure $\A$ takes a tournament $U$ and returns an FVS $\A(U)$ of $U$. If $U$ is transitive, it returns $\varnothing$. Otherwise it builds several \emph{candidates}, each of which is an FVS of $U$ obtained from recursive calls on proper induced subtournaments, and returns a candidate of minimum size. Throughout a call we write
\[
 n=|V(U)|\qquad\text{and}\qquad d=d(U)\ge1 .
\]
All neighborhoods, outdegrees, witness sets, and positions refer to the input $U$ of the current call. A recursive call on a subtournament recomputes all of these quantities for its own input.

\paragraph{The matching candidate.}
An arc of $U$ is \emph{marked} if it has at least $d/2$ witnesses. Let $M$ be the maximal matching in the set of marked arcs. The \emph{matching candidate} is
\[
 V(M)\cup\A\bigl(U-V(M)\bigr).
\]
An arc with $d$ witnesses is marked, so $M\neq\varnothing$. Every marked arc has an end in $V(M)$. Hence every arc of $U-V(M)$ has fewer than $d/2$ witnesses in $U$, and by \cref{obs:monotone}
\begin{equation}\label{eq:halving}
 d\bigl(U-V(M)\bigr)<d/2 .
\end{equation}

The remaining candidates depend on whether the call is short or long.

\begin{definition}\label{def:short}
A cyclic tournament $U$ is \emph{short} if $|V(U)|\le434\,d(U)$, and \emph{long} otherwise.
\end{definition}

\paragraph{Short calls: witness candidates.}
Let $U$ be short. Scan the marked arcs in the fixed order and maintain a family $\Wit$ of vertex sets, initially empty: when the arc $e$ is scanned, add $Z_e$ to $\Wit$ unless $\Wit$ already contains a set $C$ with $|C\sym Z_e|\le d/8$. For every $C\in\Wit$ the set
\[
 C\cup\A(U-C)
\]
is a \emph{witness candidate}. By construction:
\begin{enumerate}[label=\textup{(W\arabic*)}]
\item\label{it:W-nonempty} every $C\in\Wit$ is the witness set of a marked arc, so $|C|\ge d/2$ and in particular $C\ne\varnothing$;
\item\label{it:W-net} for every marked arc $e$ there is a set $C\in\Wit$ with $|C\sym Z_e|\le d/8$;
\item\label{it:W-packing} any two distinct members of $\Wit$ have symmetric difference larger than $d/8$.
\end{enumerate}

\paragraph{Long calls: bars and cuts.}
Let $U$ be long. Let $v_1,\dots,v_n$ be the degree order of $U$ in which ties are broken by the fixed order, and for integers $a\le b$ let
\[
 \Vint ab=\{v_i:a\le i\le b,\ 1\le i\le n\}.
\]
The parameters of a long call are listed in \cref{tab:parameters}. For $i=1,\dots,I$, where $I=\lfloor n/K\rfloor-1$, the $i$-th \emph{bar} is the position $a_i=iK$. Since $n>434d=6.2K$, we have
\begin{equation}\label{eq:bars}
 I\ge5\qquad\text{and}\qquad K\le n-a_I<2K .
\end{equation}
The \emph{window} of a bar $a$ is the set $\Vint{a+1}{a+\ell}$ of the $\ell$ vertices immediately after the bar; its elements are the \emph{pivots} of the bar.

\begin{table}[htbp]
\centering
\small
\begin{tabular}{@{}lll@{}}
\toprule
Parameter & Value & Role\\
\midrule
$\ell$ & $7d$ & bound on the span of a backward arc (\cref{cor:local})\\
$K$ & $10\ell=70d$ & distance between consecutive bars\\
$\delta$ & $d^2/n$ & tolerance when selecting pivot cuts\\
\midrule
 & $d/2$ & number of witnesses that makes an arc marked\\
 & $d/8$ & tolerance when selecting witness candidates\\
 & $3K+\ell=217d$ & largest number of vertices of a piece (\cref{lem:pieces})\\
 & $2(3K+\ell)=434d$ & a call on at most this many vertices is short\\
\bottomrule
\end{tabular}
\caption{Parameters of a call with witness bound $d$ on $n$ vertices. The first three are used only in long calls.}
\label{tab:parameters}
\end{table}

A \emph{cut} $Q$ at a bar $a$ is specified by its \emph{left side} $L_Q\subseteq V(U)$. There are two kinds of cuts at $a$:
\begin{itemize}
\item the \emph{prefix cut}, with left side $\Vint1a$;
\item for each pivot $q$ of $a$, the \emph{pivot cut} of $q$, with left side $N^-_U(q)$. Note that $q$ itself lies on the right.
\end{itemize}
Not all pivot cuts are used. Scan the pivots of $a$ in increasing order of position and \emph{keep} a pivot $q$ unless some previously kept pivot $q'$ satisfies $|N^-_U(q)\sym N^-_U(q')|\le\delta$. The set $\Cuts_a$ of cuts \emph{offered} at $a$ consists of the prefix cut and the pivot cuts of the kept pivots. By construction:
\begin{enumerate}[label=\textup{(C\arabic*)}]
\item\label{it:C-net} for every pivot $q$ of $a$ there is a kept pivot $q'$ of $a$ with $|N^-_U(q)\sym N^-_U(q')|\le\delta$;
\item\label{it:C-packing} the in-neighborhoods of any two distinct kept pivots of $a$ have symmetric difference larger than $\delta$.
\end{enumerate}

Let $Q$ be a cut. An arc $y\to x$ of $U$ is \emph{returning} for $Q$ if $x\in L_Q$ and $y\notin L_Q$. Let $M_Q$ be the maximal matching in the set of returning arcs of $Q$, and let $X_Q=V(M_Q)$. Thus
\begin{enumerate}[label=\textup{(C\arabic*)},resume]
\item\label{it:C-cover} every returning arc of $Q$ has an end in $X_Q$.
\end{enumerate}
The matching $M_Q$ is computed in $U$ and depends only on $Q$, not on the cuts chosen at other bars. We also use two artificial cuts $\Qbot$ and $\Qtop$ with
\[
 L_{\Qbot}=\varnothing,\qquad L_{\Qtop}=V(U),\qquad X_{\Qbot}=X_{\Qtop}=\varnothing .
\]

\begin{figure}[htbp]
\centering
\begin{tikzpicture}[x=1.6cm,y=1cm,font=\small]
  % horizontal unit = \ell ; the bar is at x = 0
  % membership bands (above the axis)
  \fill[gray!30]   (-3.5,0.18) rectangle (-1,0.5);
  \fill[orange!30] (-1,0.18) rectangle (2,0.5);
  \fill[gray!10]   (2,0.18) rectangle (4.2,0.5);
  \node at (-2.25,0.34) {always in $L_Q$};
  \node at (0.5,0.34) {depends on the cut $Q$};
  \node at (3.1,0.34) {never in $L_Q$};
  % window
  \fill[blue!22] (0,0.62) rectangle (1,0.86);
  \node[right] at (1.02,0.74) {window (pivots)};
  % region containing all returning arcs
  \draw[decorate,decoration={brace,amplitude=5pt}] (-1.98,1.12) -- (2.98,1.12)
     node[midway,above=6pt] {all returning arcs of $Q$, hence $X_Q$, lie here};
  % axis and ticks
  \draw[-{Stealth[length=2mm]}] (-3.5,0) -- (4.45,0);
  \foreach \x/\lab in {-2/{a-2\ell},-1/{a-\ell},1/{a+\ell},2/{a+2\ell},3/{a+3\ell}}{
     \draw (\x,-0.1) -- (\x,0.1);
     \node[below] at (\x,-0.12) {$\lab$};}
  \draw[very thick] (0,-0.16) -- (0,0.16);
  \node[below] at (0,-0.12) {bar $a$};
\end{tikzpicture}
\caption{The shape of a cut $Q$ at a bar $a$ (\cref{lem:cut-shape}); positions increase to the right. The pivots are the $\ell$ vertices of the window. The left side $L_Q$ contains every vertex up to position $a-\ell$ and no vertex beyond position $a+2\ell$, and the deleted set $X_Q$ lies within positions $a-2\ell+1,\dots,a+3\ell$.}
\label{fig:cut}
\end{figure}
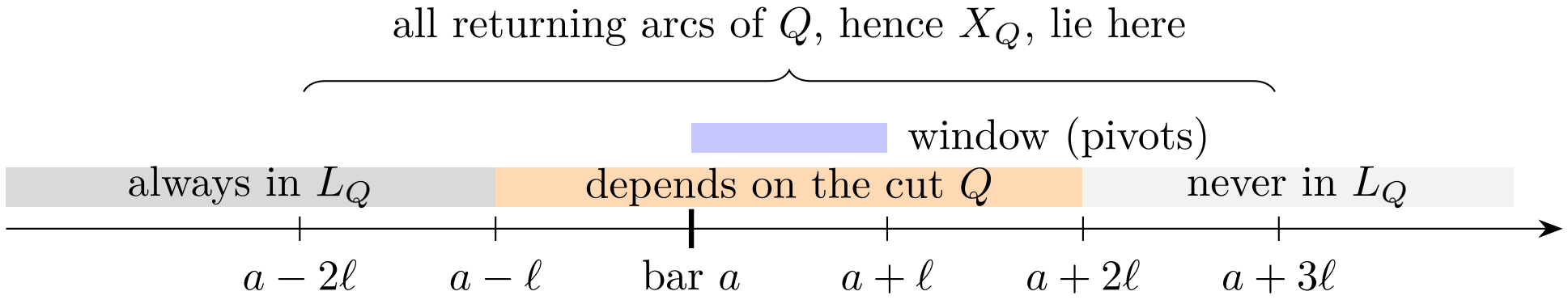

\paragraph{Long calls: runs and pieces.}
A long call performs two \emph{runs}, one for each parity $\pi\in\{0,1\}$. Fix $\pi$ and let $b_1<b_2<\dots<b_t$ be the bars $a_i$ with $i\equiv\pi\pmod2$; these are the bars \emph{of the run}. By~\eqref{eq:bars} we have $t\ge2$. Put
\[
 \Cuts_0=\{\Qbot\},\qquad \Cuts_j=\Cuts_{b_j}\ \ (1\le j\le t),\qquad \Cuts_{t+1}=\{\Qtop\}.
\]
A \emph{cut sequence} of the run is a tuple $\mathbf Q=(Q_0,Q_1,\dots,Q_{t+1})$ with $Q_j\in\Cuts_j$ for all $j$. For cuts $P\in\Cuts_{j-1}$ and $Q\in\Cuts_j$ the \emph{piece} between $P$ and $Q$ is
\begin{equation}\label{eq:piece}
 B(P,Q)=(L_Q\setminus L_P)\setminus(X_P\cup X_Q).
\end{equation}
For example, the piece between the prefix cuts at $b_{j-1}$ and $b_j$ consists of the vertices $v_{b_{j-1}+1},\dots,v_{b_j}$ that are not ends of the two matchings. The \emph{solution} and the \emph{cost} of a cut sequence $\mathbf Q$ are
\begin{align}
 F(\mathbf Q)&=\bigcup_{j=1}^{t}X_{Q_j}\ \cup\ \bigcup_{j=1}^{t+1}\A\bigl(U[B(Q_{j-1},Q_j)]\bigr),\label{eq:seq-solution}\\
 \cost(\mathbf Q)&=\sum_{j=1}^{t}|X_{Q_j}|+\sum_{j=1}^{t+1}\bigl|\A\bigl(U[B(Q_{j-1},Q_j)]\bigr)\bigr|.\label{eq:seq-cost}
\end{align}
The \emph{run candidate} of parity $\pi$ is $F(\mathbf Q)$ for a cut sequence $\mathbf Q$ of minimum cost.

\paragraph{The dynamic program.}
For each $j\in\{1,\ldots,t+1\}$ and every pair $(P,Q)\in\Cuts_{j-1}\times\Cuts_j$, we recursively compute $F_{P,Q}\coloneqq\A(U[B(P,Q)])$. These calls include the pairs involving an artificial end cut. The piece depends only on $P$ and $Q$, so we can use the same answer for every cut sequence containing this pair. We now choose one cut per bar from left to right. Set $D(\Qbot)=0$, and for $j=1,\dots,t+1$ and every $Q\in\Cuts_j$ compute
\begin{equation}\label{eq:parity-recurrence}
 D(Q)=|X_Q|+\min_{P\in\Cuts_{j-1}}\Bigl(D(P)+|F_{P,Q}|\Bigr),
\end{equation}
storing a minimizing predecessor $P$ of $Q$ together with the set $F_{P,Q}$. By induction on $j$, the value $D(Q)$ is the minimum of $\sum_{i\le j}|X_{Q_i}|+\sum_{i\le j}|\A(U[B(Q_{i-1},Q_i)])|$ over all choices $Q_0\in\Cuts_0,\dots,Q_{j-1}\in\Cuts_{j-1}$ with $Q_j=Q$. In particular $D(\Qtop)$ is the minimum cost of a cut sequence, and following the stored predecessors back from $\Qtop$ yields a cut sequence attaining it.

\Cref{alg:rec} summarizes the procedure, and \cref{alg:unweighted} the complete unweighted algorithm.

\begin{algobox}[label=alg:rec]{the recursive procedure $\A(U)$}
\begin{enumerate}[leftmargin=1.6em,itemsep=2pt,topsep=0pt]
\item If $U$ is transitive, return $\varnothing$. Otherwise let $n=|V(U)|$ and $d=d(U)$.
\item \emph{Matching candidate.} Mark the arcs with at least $d/2$ witnesses, let $M$ be the maximal matching in the set of marked arcs, and form $V(M)\cup\A(U-V(M))$.
\item \emph{Short call} ($n\le434d$). Compute the family $\Wit$ of witness sets, and form the witness candidate $C\cup\A(U-C)$ for every $C\in\Wit$.
\item \emph{Long call} ($n>434d$). Compute the degree order, the bars $a_1,\dots,a_I$, and for every bar $a$ the offered cuts $\Cuts_a$ with their sets $L_Q$ and $X_Q$. For each parity, consider the bars of that run in order, with the artificial cuts at the two ends. For every pair $(P,Q)$ of offered cuts at consecutive positions in this sequence, recursively compute a feedback vertex set of the piece $U[B(P,Q)]$. Use recurrence~\eqref{eq:parity-recurrence} to choose one cut per bar minimizing the total number of deleted vertices, and form the run candidate $F(\mathbf Q)$ for the resulting sequence $\mathbf Q$.
\item Return a candidate of minimum size.
\end{enumerate}
\end{algobox}

\begin{algobox}[label=alg:unweighted]{the unweighted algorithm}
Given a tournament $T$, compute $(F_0,U)$ by the reduction of \cref{sec:preprocess} and return $F_0\cup\A(U)$.
\end{algobox}

\subsection{The geometry of cuts}\label{sec:geometry}
We now show that the cuts of a run fit together: left sides are nested, deletion sets are disjoint, and after the deletions all arcs between different pieces point forward. Everything follows from the fact that backward arcs are short. \Cref{fig:cut} illustrates the first lemma.

\begin{lemma}\label{lem:cut-shape}
Let $U$ be a long tournament and let $Q$ be the prefix cut or a pivot cut at a bar $a$. Then
\begin{enumerate}[label=\textup{(\roman*)}]
\item\label{it:shape-L} $\Vint{1}{a-\ell}\subseteq L_Q\subseteq\Vint{1}{a+2\ell}$, and
\item\label{it:shape-X} both ends of every returning arc of $Q$ lie in $\Vint{a-2\ell+1}{a+3\ell}$; in particular $X_Q\subseteq\Vint{a-2\ell+1}{a+3\ell}$.
\end{enumerate}
\end{lemma}
\begin{proof}
\ref{it:shape-L} This is clear for the prefix cut. Let $Q$ be the pivot cut of $q$ and let $p=\pos(q)$, so $a+1\le p\le a+\ell$ and $L_Q=N^-_U(q)$. A vertex $x$ with $\pos(x)\le a-\ell$ lies more than $\ell$ positions before $q$. By \cref{cor:local}\ref{it:local-arc} the arc between $x$ and $q$ is not backward, so $x\to q$ and $x\in L_Q$. A vertex $x$ with $\pos(x)>a+2\ell$ lies more than $\ell$ positions after $q$, so for the same reason $q\to x$ and $x\notin L_Q$.

\ref{it:shape-X} Let $y\to x$ be a returning arc of $Q$. By~\ref{it:shape-L}, $x\in L_Q$ gives $\pos(x)\le a+2\ell$, and $y\notin L_Q$ gives $\pos(y)\ge a-\ell+1$. If $\pos(y)<\pos(x)$, both positions lie between $a-\ell+1$ and $a+2\ell$. Otherwise $y\to x$ is a backward arc, so $\pos(y)-\pos(x)\le\ell$ by \cref{cor:local}\ref{it:local-arc}; hence $\pos(y)\le a+3\ell$ and $\pos(x)\ge a-2\ell+1$.
\end{proof}

\begin{lemma}\label{lem:pieces}
Let $U$ be a long tournament and let $\mathbf Q=(Q_0,\dots,Q_{t+1})$ be a cut sequence of one of its two runs. Write $L_j=L_{Q_j}$, $X_j=X_{Q_j}$, $X=\bigcup_{j=1}^tX_j$, and $B_j=B(Q_{j-1},Q_j)$ for $1\le j\le t+1$. Then:
\begin{enumerate}[label=\textup{(\roman*)}]
\item\label{it:nested} $\varnothing=L_0\subseteq L_1\subseteq\dots\subseteq L_{t+1}=V(U)$;
\item\label{it:disjoint} $X_j\subseteq L_{j+1}\setminus L_{j-1}$ for $1\le j\le t$; in particular the sets $X_1,\dots,X_t$ are pairwise disjoint;
\item\label{it:partition} $B_j=(L_j\setminus L_{j-1})\setminus X$ for all $j$, so the sets $X_1,\dots,X_t,B_1,\dots,B_{t+1}$ partition $V(U)$;
\item\label{it:forward} if $x\in B_i$ and $y\in B_j$ with $i<j$, then $x\to y$;
\item\label{it:size} $|B_j|\le3K+\ell=217d$ for all $j$.
\end{enumerate}
\end{lemma}
\begin{proof}
Let $b_1<\dots<b_t$ be the bars of the run, so $b_{j+1}-b_j=2K=20\ell$ for $1\le j<t$.

\ref{it:nested} For $1\le j<t$, \cref{lem:cut-shape}\ref{it:shape-L} gives $L_j\subseteq\Vint1{b_j+2\ell}\subseteq\Vint1{b_{j+1}-\ell}\subseteq L_{j+1}$. The inclusions $L_0\subseteq L_1$ and $L_t\subseteq L_{t+1}$ are trivial.

\ref{it:disjoint} By \cref{lem:cut-shape}\ref{it:shape-X}, $X_j\subseteq\Vint{b_j-2\ell+1}{b_j+3\ell}$. If $j<t$, then $b_j+3\ell\le b_{j+1}-\ell$, so $X_j\subseteq L_{j+1}$ by \cref{lem:cut-shape}\ref{it:shape-L}; for $j=t$ this is trivial. If $j>1$, then $L_{j-1}\subseteq\Vint1{b_{j-1}+2\ell}$ and $b_{j-1}+2\ell<b_j-2\ell+1$, so $X_j\cap L_{j-1}=\varnothing$; for $j=1$ this is trivial. Finally, for $i<j$ the sets $X_i$ and $X_j$ lie in the position intervals $[b_i-2\ell+1,\,b_i+3\ell]$ and $[b_j-2\ell+1,\,b_j+3\ell]$, which are disjoint because $b_j-b_i\ge2K>5\ell$.

\ref{it:partition} By~\ref{it:nested}, the sets $L_j\setminus L_{j-1}$, $1\le j\le t+1$, partition $V(U)$. By~\ref{it:nested} and~\ref{it:disjoint}, a set $X_i$ with $i\le j-2$ is contained in $L_{j-1}$, and a set $X_i$ with $i\ge j+1$ is disjoint from $L_j$. So $X_{j-1}$ and $X_j$ are the only sets among $X_1,\dots,X_t$ that can meet $L_j\setminus L_{j-1}$, and the claim follows from the definition~\eqref{eq:piece}.

\ref{it:forward} Suppose that $y\to x$. Since $i<j$ we have $1\le i\le t$, $x\in L_i$, and $y\notin L_{j-1}\supseteq L_i$. So $y\to x$ is a returning arc of $Q_i$, and by~\ref{it:C-cover} one of $x,y$ lies in $X_i\subseteq X$. This contradicts~\ref{it:partition}.

\ref{it:size} By \cref{lem:cut-shape}\ref{it:shape-L}, for $2\le j\le t$ we have $B_j\subseteq\Vint{b_{j-1}-\ell+1}{b_j+2\ell}$, a set of $2K+3\ell$ vertices. Since $b_1\le2K$, the first piece satisfies $B_1\subseteq\Vint1{2K+2\ell}$. Since $b_t\ge a_{I-1}=a_I-K$, we get $n-b_t<3K$ from~\eqref{eq:bars}, and $B_{t+1}\subseteq\Vint{b_t-\ell+1}{n}$ has fewer than $3K+\ell$ vertices. As $K>2\ell$, all three bounds are at most $3K+\ell$.
\end{proof}

\begin{lemma}\label{lem:feasible}
Let $U$ be a tournament. Every recursive call made by $\A(U)$ has an input with fewer vertices than $U$, and $\A(U)$ is an FVS of $U$. Moreover, in a long call, $|F(\mathbf Q)|=\cost(\mathbf Q)$ for every cut sequence $\mathbf Q$ of either run.
\end{lemma}
\begin{proof}
We use induction on $n=|V(U)|$. If $U$ is transitive, no recursive call is made and $\varnothing$ is an FVS. Let $U$ be cyclic. The matching $M$ is not empty, and the members of $\Wit$ are not empty by~\ref{it:W-nonempty}, so the calls for the matching candidate and the witness candidates are on fewer vertices. In a long call every piece has at most $217d<n$ vertices by \cref{lem:pieces}\ref{it:size}. Hence all recursive calls are on fewer vertices, the procedure terminates, and by induction each recursive call returns an FVS of its input.

If $F'$ is an FVS of $U-C$ for a set $C\subseteq V(U)$, then $C\cup F'$ is an FVS of $U$; so the matching candidate and the witness candidates are feasible. Consider a cut sequence $\mathbf Q$ of a long call and use the notation of \cref{lem:pieces}. By \cref{lem:pieces}\ref{it:partition} the sets on the right-hand side of~\eqref{eq:seq-solution} are pairwise disjoint, which gives $|F(\mathbf Q)|=\cost(\mathbf Q)$. Moreover, the vertices of $U-F(\mathbf Q)$ are partitioned into the sets $B_j\setminus\A(U[B_j])$, each of which induces an acyclic tournament, and by \cref{lem:pieces}\ref{it:forward} every arc between two different sets of this partition goes from the set with the smaller index to the set with the larger index. A directed cycle can therefore not contain vertices from two different sets, and $U-F(\mathbf Q)$ is acyclic.
\end{proof}

\section{The approximation guarantee}\label{sec:approx}
Fix an FVS $H$ of $U$. We prove by induction that $|\A(U)|\le 2|H|$. Suppose $U$ is cyclic, and let $M$ be the matching of marked arcs used by the algorithm. If $H$ meets every arc of $M$, then $|V(M)|\le 2|H\cap V(M)|$, and induction on $U-V(M)$ gives the desired bound for the matching candidate. Otherwise, fix an arc $e\in M$ with both ends outside $H$. Every witness of $e$ belongs to $H$, and $e$ has at least $d(U)/2$ witnesses. In a short call, the witness candidate associated with a representative of $Z_e$ gives the stronger bound in \cref{thm:approx}\ref{it:approx-saving}. In a long call, \cref{lem:parity-locality} shows that one of the two runs keeps $e$ and all its witnesses in one piece for every choice of cuts. The recursive call on that piece is short, and its stronger bound offsets the total additive error of the cuts supplied by \cref{lem:cut-cost}.

\subsection{One of the two runs preserves a given arc and its witnesses}
For an arc $e=u\to v$ of $U$ write $G_e=\{u,v\}\cup Z_e$.

\begin{lemma}\label{lem:parity-locality}
Let $U$ be a long tournament and let $e$ be an arc of $U$ with at least one witness. Then there is a parity $\pi\in\{0,1\}$ such that for every cut sequence $\mathbf Q$ of the run of parity $\pi$, the set $G_e$ is contained in a single piece of $\mathbf Q$.
\end{lemma}
\begin{proof}
Let $e=u\to v$ and $p=\pos(u)$. By \cref{cor:local}\ref{it:local-group}, the positions of all vertices of $G_e$ lie in the interval $[p-2\ell,p+2\ell]$. Call a bar $a$ \emph{close} if $p-5\ell\le a<p+4\ell$, and \emph{far} otherwise. Two bars differ by at least $K=10\ell>9\ell$, so at most one bar is close. Let $\pi$ be a parity such that the close bar, if there is one, is not a bar of the run of parity $\pi$.

Let $Q$ be a cut at a far bar $a$. We claim that $G_e\cap X_Q=\varnothing$ and that either $G_e\subseteq L_Q$ or $G_e\cap L_Q=\varnothing$. If $a\ge p+4\ell$, then all positions of $G_e$ are at most $p+2\ell\le a-2\ell$, so $G_e\subseteq\Vint1{a-2\ell}$; by \cref{lem:cut-shape} this set is contained in $L_Q$ and disjoint from $X_Q$. If $a<p-5\ell$, then all positions of $G_e$ are at least $p-2\ell>a+3\ell$, and by \cref{lem:cut-shape} no vertex at such a position belongs to $L_Q$ or to $X_Q$.

Now let $\mathbf Q=(Q_0,\dots,Q_{t+1})$ be a cut sequence of the run of parity $\pi$. All its bars are far, so by the claim $G_e$ is disjoint from $X=\bigcup_jX_{Q_j}$, and for every $j$ the set $G_e$ is contained in $L_{Q_j}$ or disjoint from it; this also holds for the artificial cuts. Let $j$ be the smallest index with $G_e\subseteq L_{Q_j}$. Then $j\ge1$, and $G_e$ is disjoint from $L_{Q_{j-1}}$. Hence $G_e\subseteq(L_{Q_j}\setminus L_{Q_{j-1}})\setminus X$, which is the piece $B(Q_{j-1},Q_j)$ by \cref{lem:pieces}\ref{it:partition}.
\end{proof}

\begin{figure}[htbp]
\centering
\begin{tikzpicture}[x=1.45cm,y=1cm,font=\small]
  % group G_e sits just after bar 3
  \foreach \yy/\name in {0/{odd bars},-1.7/{even bars}}{
    \begin{scope}[yshift=\yy cm]
      \draw[-{Stealth[length=2mm]}] (0.3,0) -- (9.1,0);
      \foreach \i in {1,...,8}{\draw[gray] (\i,-0.1) -- (\i,0.1);}
      \fill[red!60] (3.12,-0.09) rectangle (3.5,0.09);
      \node[left] at (0.3,0) {\name};
    \end{scope}}
  % odd run
  \foreach \i in {1,3,5,7}{
    \fill[orange!28] (\i-0.2,-0.2) rectangle (\i+0.3,0.2);
    \draw[very thick] (\i,-0.38) -- (\i,0.38);
    \node[above] at (\i,0.38) {$a_{\i}$};}
  \fill[red!60] (3.12,-0.09) rectangle (3.5,0.09);
  % even run
  \begin{scope}[yshift=-1.7cm]
  \foreach \i in {2,4,6,8}{
    \fill[orange!28] (\i-0.2,-0.2) rectangle (\i+0.3,0.2);
    \draw[very thick] (\i,-0.38) -- (\i,0.38);
    \node[above] at (\i,0.38) {$a_{\i}$};}
  \fill[red!60] (3.12,-0.09) rectangle (3.5,0.09);
  \draw[decorate,decoration={brace,mirror,amplitude=5pt}] (2.32,-0.5) -- (3.78,-0.5)
     node[midway,below=6pt] {one piece, containing $G_e$};
  \end{scope}
  \node[red!70!black,above] at (3.5,0.82) {$G_e$};
  \draw[red!70!black,-{Stealth[length=1.6mm]}] (3.45,0.86) -- (3.36,0.14);
\end{tikzpicture}
\caption{The two runs of a long call with eight bars. A cut at a bar $a$ can split or delete only vertices at positions $a-2\ell+1,\dots,a+3\ell$ (shaded). The set $G_e$, consisting of the ends of an arc $e$ and its witnesses, spans at most $4\ell$ positions, while the bars are $10\ell$ positions apart. Here $G_e$ is close to the bar $a_3$; in the run that uses only the even bars it lies inside a single piece, whatever cuts are chosen.}
\label{fig:runs}
\end{figure}
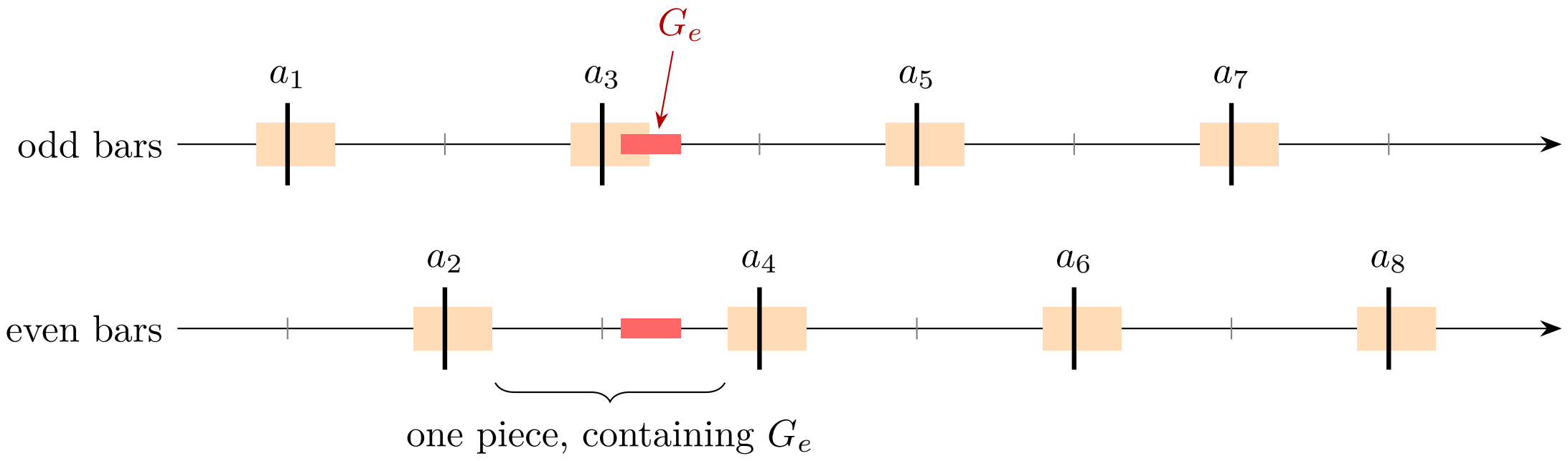

\subsection{The cost of a cut}
\begin{lemma}\label{lem:cut-cost}
Let $U$ be a long tournament, let $H$ be an FVS of $U$, and let $a$ be a bar. Then some offered cut $Q\in\Cuts_a$ satisfies
\[
 |X_Q|\le2|H\cap X_Q|+2\delta .
\]
\end{lemma}
\begin{proof}
For a cut $Q$, let $\mu(Q)$ be the number of arcs of $M_Q$ that are not met by $H$. The arcs of $M_Q$ are pairwise disjoint, so $|M_Q|-\mu(Q)\le|H\cap X_Q|$ and
\begin{equation}\label{eq:mu}
 |X_Q|=2|M_Q|\le2|H\cap X_Q|+2\mu(Q).
\end{equation}
It suffices to find $Q\in\Cuts_a$ with $\mu(Q)\le\delta$.

\noindent\emph{Case 1: $H$ contains every pivot of $a$.} Let $Q$ be the prefix cut. A returning arc $y\to x$ of $Q$ has $\pos(x)\le a<\pos(y)$, so it is a backward arc, and $\pos(y)\le\pos(x)+\ell\le a+\ell$ by \cref{cor:local}\ref{it:local-arc}. Thus $y$ is a pivot of $a$ and belongs to $H$. Hence $\mu(Q)=0$.

\noindent\emph{Case 2: some pivot $q$ of $a$ is not in $H$.} We first show that $H$ meets every arc $y\to x$ with $x\in N^-_U(q)$ and $y\notin N^-_U(q)$. Indeed, $x\to q$ and $y\to x$ imply $y\ne q$, so $y\notin N^-_U(q)$ means $q\to y$. Therefore $q\to y\to x\to q$ is a directed triangle, and since $q\notin H$, the set $H$ contains $x$ or $y$.

By~\ref{it:C-net} there is a kept pivot $q'$ with $|N^-_U(q)\sym N^-_U(q')|\le\delta$. Let $Q\in\Cuts_a$ be the pivot cut of $q'$, so $L_Q=N^-_U(q')$. Consider an arc $y\to x$ of $M_Q$ that is not met by $H$. We have $x\in L_Q$ and $y\notin L_Q$. By the previous paragraph it is not the case that $x\in N^-_U(q)$ and $y\notin N^-_U(q)$. So $x\notin N^-_U(q)$ or $y\in N^-_U(q)$, and in either case one end of the arc lies in $N^-_U(q)\sym N^-_U(q')$. Since the arcs of $M_Q$ are pairwise disjoint, at most $\delta$ of them are not met by $H$, that is, $\mu(Q)\le\delta$.
\end{proof}

\subsection{Factor two}
\begin{theorem}\label{thm:approx}
Let $U$ be a tournament and let $H$ be an FVS of $U$.
\begin{enumerate}[label=\textup{(\alph*)}]
\item\label{it:approx-two} $|\A(U)|\le2|H|$.
\item\label{it:approx-saving} If $U$ is short and $e$ is a marked arc of $U$ with both ends outside $H$, then
\[
 |\A(U)|\le2|H|-|Z_e|+\frac{d(U)}{8}.
\]
\end{enumerate}
\end{theorem}
\begin{proof}
We prove both statements by induction on $n=|V(U)|$. By \cref{lem:feasible} all recursive calls are on fewer vertices, so the induction hypothesis applies to them. If $U$ is transitive, then $\A(U)=\varnothing$ and~\ref{it:approx-two} holds, while~\ref{it:approx-saving} is void because a short tournament is cyclic by definition. Let $U$ be cyclic and write $d=d(U)$.

\medskip\noindent\textit{Proof of~\ref{it:approx-saving}.}
By \cref{lem:forced}, $Z_e\subseteq H$. By~\ref{it:W-net} there is a set $C\in\Wit$ with $|C\sym Z_e|\le d/8$. The set $H\setminus C$ is an FVS of $U-C$, so the induction hypothesis~\ref{it:approx-two} bounds the size of the witness candidate of $C$:
\[
 |\A(U)|\le|C|+|\A(U-C)|\le|C|+2|H\setminus C|=2|H|-\bigl(2|H\cap C|-|C|\bigr).
\]
Since $Z_e\subseteq H$,
\[
 2|H\cap C|-|C|\ \ge\ 2|Z_e\cap C|-|C|=|Z_e\cap C|-|C\setminus Z_e|=|Z_e|-|C\sym Z_e|\ \ge\ |Z_e|-\frac d8 ,
\]
which proves~\ref{it:approx-saving}.

\medskip\noindent\textit{Proof of~\ref{it:approx-two}.}
Recall that $M$ is the maximal matching in the set of marked arcs.

\noindent\emph{Case 1: $H$ meets every arc of $M$.} Then $|V(M)|\le2|H\cap V(M)|$. The set $H\setminus V(M)$ is an FVS of $U-V(M)$, so by induction the matching candidate has size
\[
 |V(M)|+|\A(U-V(M))|\le2|H\cap V(M)|+2|H\setminus V(M)|=2|H| .
\]

\noindent\emph{Case 2: some arc $e\in M$ has both ends outside $H$.} The arc $e$ is marked, so $|Z_e|\ge d/2$.

If $U$ is short, then~\ref{it:approx-saving}, which we have already proved for $U$, gives $|\A(U)|\le2|H|-d/2+d/8\le2|H|$.

Let $U$ be long. Let $\pi$ be the parity provided by \cref{lem:parity-locality} for the arc $e$, and let $b_1<\dots<b_t$ be the bars of the run of parity $\pi$. For each $j\in\{1,\dots,t\}$ choose a cut $Q_j\in\Cuts_{b_j}$ with
\begin{equation}\label{eq:cut-choice}
 |X_{Q_j}|\le2|H\cap X_{Q_j}|+2\delta ,
\end{equation}
which exists by \cref{lem:cut-cost}, and let $\mathbf Q=(\Qbot,Q_1,\dots,Q_t,\Qtop)$. Write $X_j=X_{Q_j}$ and let $B_1,\dots,B_{t+1}$ be the pieces of $\mathbf Q$. By the choice of $\pi$ there is an index $j^*$ with $G_e\subseteq B_{j^*}$.

We first examine the piece $B^*=B_{j^*}$. Let $U^*=U[B^*]$ and $d^*=d(U^*)$. By \cref{obs:monotone}, the witness set of $e$ in $U^*$ is $Z_e$, and $d^*\le d$. Therefore
\[
 \frac d2\le|Z_e|\le d^*\le d .
\]
It follows that $U^*$ is cyclic; that $|B^*|\le217d\le434d^*$ by \cref{lem:pieces}\ref{it:size}, so $U^*$ is short; and that $e$ is marked in $U^*$, because $|Z_e|\ge d/2\ge d^*/2$. Moreover $H\cap B^*$ is an FVS of $U^*$ that avoids both ends of $e$. The induction hypothesis~\ref{it:approx-saving} for $U^*$ gives
\begin{equation}\label{eq:special-piece}
 |\A(U^*)|\le2|H\cap B^*|-|Z_e|+\frac{d^*}8\le2|H\cap B^*|-\frac{3d}8 .
\end{equation}
For every $j\ne j^*$, the induction hypothesis~\ref{it:approx-two} gives $|\A(U[B_j])|\le2|H\cap B_j|$. Summing these bounds, \eqref{eq:special-piece}, and~\eqref{eq:cut-choice} over all $j$, and using that the sets $X_1,\dots,X_t,B_1,\dots,B_{t+1}$ partition $V(U)$ (\cref{lem:pieces}\ref{it:partition}), we obtain
\[
 \cost(\mathbf Q)\le2|H|+2t\delta-\frac{3d}8 .
\]
The number of bars is $I\le n/K$, so $t\le n/K$ and
\[
 2t\delta\le\frac{2n}{70d}\cdot\frac{d^2}{n}=\frac d{35}<\frac{3d}8 .
\]
Hence $\cost(\mathbf Q)<2|H|$. The run candidate of parity $\pi$ is $F(\mathbf Q')$ for a cut sequence $\mathbf Q'$ of minimum cost, and $|F(\mathbf Q')|=\cost(\mathbf Q')\le\cost(\mathbf Q)$ by \cref{lem:feasible}. Thus $|\A(U)|\le2|H|$ also in this case.
\end{proof}

\begin{remark}\label{rem:tight}
The factor two in \cref{thm:approx}\ref{it:approx-two} is best possible for the procedure $\A$. Let $U$ be the tournament on the vertices $b,v,a_1,a_2,a_3$ with the arcs $b\to v$, $v\to a_i$ and $a_i\to b$ for $i\in\{1,2,3\}$, and $a_i\to a_j$ for $i<j$. Its directed triangles are $b\to v\to a_i\to b$ for $i\in\{1,2,3\}$, so $\{v\}$ is an FVS. The arc $b\to v$ has three witnesses, and every other arc has at most one. Hence $d(U)=3$ and $b\to v$ is the only marked arc. The matching candidate is $\{b,v\}$, and the only witness candidate is $\{a_1,a_2,a_3\}$. Therefore $\A(U)=\{b,v\}$, whatever the fixed order of the vertices is.
\end{remark}

\begin{remark}\label{rem:constants}
The proof shows where the constants of \cref{tab:parameters} come from. The value $\ell=7d$ is dictated by \cref{lem:order}. The spacing $K$ of the bars must exceed $9\ell$, so that at most one bar is close to a given arc (\cref{lem:parity-locality}); this also makes the cuts of a run independent (\cref{lem:pieces}). A call is short if it has at most twice as many vertices as the largest possible piece, relative to its witness bound; the factor two is needed because the witness bound of the piece containing $G_e$ may be as small as $d/2$. Finally, the total excess $2t\delta$ of the cuts must be smaller than the saving $d/2-d/8$, and $\delta=d^2/n$ achieves this with room to spare.
\end{remark}

\section{Polynomial running time}\label{sec:time}
Let $U$ be the $\F$-free tournament returned by the preprocessing in \cref{sec:preprocess}. Every recursive call is on an induced subtournament of $U$, so its input is also $\F$-free. The procedure $\A$ is deterministic and terminates by \cref{lem:feasible}. To bound its running time, we consider both the number and the size of its recursive calls. In a long call, let $r\coloneqq n/d$. The two runs together generate at most $\gamma r^c$ recursive pieces, each on at most $217n/r$ vertices, for absolute constants $\gamma$ and $c$. In a short call there are only a constant number of witness candidates, and each deletes at least $n/868$ vertices. To bound the number of candidates, we use the separation in symmetric difference between retained witness sets and between the in-neighborhoods of retained pivots at a bar. In-neighborhoods in $\F$-free tournaments have bounded VC-dimension (\cref{sec:vc}), so Haussler's packing lemma (\cref{sec:packing}) gives the bounds in \cref{sec:counting}. We combine these with the bounds on the sizes of the recursive calls in \cref{sec:recurrence}.

\subsection{Neighborhoods in \texorpdfstring{$\F$}{F6}-free tournaments}\label{sec:vc}
Let $\mathcal S$ be a family of subsets of a set $V$ and let $S\subseteq V$. The \emph{trace} of a set $A\in\mathcal S$ on $S$ is $A\cap S$. The family $\mathcal S$ \emph{shatters} $S$ if every subset of $S$ is the trace of some member of $\mathcal S$. If $\mathcal S$ shatters $S$, it shatters every subset of $S$. The \emph{VC-dimension} of $\mathcal S$ is the largest size of a set shattered by $\mathcal S$.

Let $J$ be the tournament on the vertex set $\{1,\dots,6\}$ with the following out-neighborhoods.
\begin{center}
\begin{tabular}{c@{\qquad}cccccc}
\toprule
$v$ & 1 & 2 & 3 & 4 & 5 & 6\\
\midrule
$N^+_J(v)$ & $\{2,3,5\}$ & $\{3,4,6\}$ & $\{4,5\}$ & $\{1,5,6\}$ & $\{2,6\}$ & $\{1,3\}$\\
\bottomrule
\end{tabular}
\end{center}
One checks directly that every pair of vertices is joined by exactly one arc. In a transitive subtournament on four vertices, the first vertex beats the other three, and these three induce a transitive tournament. In $J$ no vertex has more than three out-neighbors, only the vertices $1$, $2$, and $4$ have three, and their out-neighborhoods induce the directed triangles $2\to3\to5\to2$, $3\to4\to6\to3$, and $1\to5\to6\to1$. Hence $J$ has no transitive subtournament on four vertices, that is, $J\in\F$. Note that $J$ is \emph{two-colorable}: its vertex set is the union of the transitive triples $\{1,3,5\}$ and $\{2,4,6\}$.

\begin{lemma}\label{lem:shatter}
Let $U$ be an $\F$-free tournament. Neither the family $\{N^+_U(v):v\in V(U)\}$ of out-neighborhoods nor the family $\{N^-_U(v):v\in V(U)\}$ of in-neighborhoods shatters a set of $2^{8}$ vertices.
\end{lemma}
\begin{proof}
We use the following standard fact: for every $t\ge1$, every tournament on $2^{t-1}$ vertices contains a transitive subtournament on $t$ vertices. This is trivial for $t=1$. For $t\ge2$, pick a vertex $v$; its in-neighborhood or its out-neighborhood has at least $2^{t-2}$ vertices and contains, by induction, a transitive subtournament on $t-1$ vertices, to which $v$ can be added as last or first vertex.

Suppose that the out-neighborhoods of $U$ shatter a set of $2^{8}$ vertices. By the fact, this set contains a set $B$ of nine vertices inducing a transitive tournament, and $B$ is shattered as well. List the vertices of $B$ as
\[
 a_1,a_2,a_3,\ e_1,e_2,e_3,\ f_1,f_2,\ z
\]
so that every vertex of the list beats all later ones. For $i\in\{1,2,3\}$ let
\[
 P_i=\{a_j:j\ne i\}\cup\{e_i\}\cup\{f_i:i\le2\},
\]
and choose a vertex $y_i$ of $U$ with $N^+_U(y_i)\cap B=P_i$. The sets $P_1,P_2,P_3$ are distinct, so the vertices $y_1,y_2,y_3$ are distinct. None of them belongs to $B$: for $x\in B$, the set $N^+_U(x)\cap B$ consists of the vertices listed after $x$, whereas $P_i$ contains a vertex $a_j$ but not the last vertex $z$. We show that, whatever the arcs among $y_1,y_2,y_3$ are, some six vertices induce a copy of $J$. This contradicts the assumption that $U$ is $\F$-free.

\noindent\emph{Case 1: $y_1,y_2,y_3$ induce a transitive tournament.} Let $y_i\to y_j$, $y_j\to y_k$, and $y_i\to y_k$, where $\{i,j,k\}=\{1,2,3\}$. Put $\beta=e_j$, and put $\gamma=e_3$ if $k=3$ and $\gamma=f_k$ if $k\le2$. The vertices $a_j,\beta,\gamma$ appear in this order in the list, so $a_j\to\beta$, $\beta\to\gamma$, and $a_j\to\gamma$. From the definition of the sets $P$,
\[
 N^+_U(y_i)\cap\{a_j,\beta,\gamma\}=\{a_j\},\qquad
 N^+_U(y_j)\cap\{a_j,\beta,\gamma\}=\{\beta\},\qquad
 N^+_U(y_k)\cap\{a_j,\beta,\gamma\}=\{a_j,\gamma\}.
\]
Comparing with the table, we see that the map
\[
 y_i\mapsto1,\quad a_j\mapsto2,\quad y_j\mapsto3,\quad \beta\mapsto4,\quad y_k\mapsto5,\quad \gamma\mapsto6
\]
is an isomorphism from the subtournament induced by these six vertices to $J$.

\noindent\emph{Case 2: $y_1,y_2,y_3$ induce a directed triangle.} Let $y_q$ be the out-neighbor and $y_p$ the in-neighbor of $y_3$ among $y_1,y_2$, so that $y_p\to y_3\to y_q\to y_p$ and $\{p,q\}=\{1,2\}$. The vertices $a_q,a_3,z$ appear in this order in the list, and
\[
 N^+_U(y_p)\cap\{a_q,a_3,z\}=\{a_q,a_3\},\qquad
 N^+_U(y_3)\cap\{a_q,a_3,z\}=\{a_q\},\qquad
 N^+_U(y_q)\cap\{a_q,a_3,z\}=\{a_3\}.
\]
Here the map
\[
 z\mapsto1,\quad y_p\mapsto2,\quad y_3\mapsto3,\quad a_q\mapsto4,\quad y_q\mapsto5,\quad a_3\mapsto6
\]
is an isomorphism from the subtournament induced by these six vertices to $J$.

For in-neighborhoods, apply the argument to the tournament obtained from $U$ by reversing all arcs. Reversal exchanges in- and out-neighborhoods and preserves transitivity of vertex sets, so the reversed tournament is also $\F$-free.
\end{proof}

Throughout the rest of this section we put
 $h=2^{8}-1=255$.
By \cref{lem:shatter}, the family of in-neighborhoods of an $\F$-free tournament has VC-dimension at most $h$.

\subsection{Packings}\label{sec:packing}
We use Haussler's packing lemma in the following form.

\begin{theorem}[Haussler~\cite{Hau95}]\label{thm:haussler}
Let $\mathcal S$ be a family of subsets of an $N$-element set with VC-dimension at most $g$, where $g\ge1$, and let $k$ be an integer with $1\le k\le N$. If $\mathcal P\subseteq\mathcal S$ and $|A\sym B|\ge k$ for all distinct $A,B\in\mathcal P$, then
\[
 |\mathcal P|\le e(g+1)\Bigl(\frac{2eN}{k}\Bigr)^{g}.
\]
\end{theorem}

Haussler states the bound for families of VC-dimension exactly $g$; since its right-hand side increases with $g$, it also holds for families of smaller VC-dimension.

\begin{corollary}\label{cor:packing}
Let $U$ be an $\F$-free tournament with $n$ vertices and let $0<\rho\le n$. If $x_1,\dots,x_m$ are vertices of $U$ such that $|N^-_U(x_i)\sym N^-_U(x_j)|>\rho$ for all $i\ne j$, then
\[
 m\le e(h+1)\Bigl(\frac{2en}{\rho}\Bigr)^{h}.
\]
\end{corollary}
\begin{proof}
Let $k=\lfloor\rho\rfloor+1$, so the sets $N^-_U(x_i)$ pairwise differ in at least $k$ vertices. If $k>n$, this is possible only for $m\le1$. Otherwise \cref{thm:haussler} applies to the family of in-neighborhoods of $U$ with $g=h$ and $N=n$, and $k>\rho$ gives the claim.
\end{proof}

\subsection{The number of candidates}\label{sec:counting}
\begin{lemma}\label{lem:counting}
Let $U$ be a cyclic $\F$-free tournament with $n$ vertices and witness bound $d$, and let $r=n/d$.
\begin{enumerate}[label=\textup{(\roman*)}]
\item\label{it:count-wit} If $U$ is short, then $|\Wit|\le\kappa$, where $\kappa=e^2(h+1)^2(27776\,e)^{2h}$.
\item\label{it:count-cuts} If $U$ is long, then $|\Cuts_a|\le\min\{\ell+1,\sigma\}$ for every bar $a$, where $\sigma=(h+1)(2e)^{h+1}r^{2h}$.
\item\label{it:count-pieces} If $U$ is long, then the two runs together make at most $\min\{n^2,r\sigma^2\}$ recursive calls.
\end{enumerate}
\end{lemma}
\begin{proof}
\ref{it:count-wit} A witness set is the difference of two in-neighborhoods by~\eqref{eq:witness}, so we count pairs of in-neighborhoods. Choose a maximal set $R$ of vertices whose in-neighborhoods pairwise have symmetric difference larger than $d/32$. By \cref{cor:packing} with $\rho=d/32$ and $n\le434d$,
\[
 |R|\le e(h+1)\Bigl(\frac{64en}{d}\Bigr)^{h}\le e(h+1)(27776\,e)^{h}.
\]
By maximality, every vertex $x$ has a \emph{representative} $x'\in R$ with $|N^-_U(x)\sym N^-_U(x')|\le d/32$. For each $C\in\Wit$ fix an arc $u\to v$ with $C=Z_{uv}$, and assign to $C$ the pair $(u',v')\in R\times R$. For arbitrary sets we have $(A\setminus A_1)\sym(A'\setminus A_1')\subseteq(A\sym A')\cup(A_1\sym A_1')$. Hence
\[
 \bigl|C\sym\bigl(N^-_U(u')\setminus N^-_U(v')\bigr)\bigr|\le\frac d{32}+\frac d{32}=\frac d{16}.
\]
Two members of $\Wit$ that are assigned the same pair therefore have symmetric difference at most $d/8$, and by~\ref{it:W-packing} they are equal. So $|\Wit|\le|R|^2\le\kappa$.

\ref{it:count-cuts} A bar has $\ell$ pivots, so $|\Cuts_a|\le\ell+1$. By~\ref{it:C-packing}, the in-neighborhoods of the kept pivots have pairwise symmetric difference larger than $\delta=d^2/n$. By \cref{cor:packing} with $\rho=\delta$, there are at most $e(h+1)(2en/\delta)^{h}=e(h+1)(2e)^hr^{2h}=\sigma/2$ kept pivots. Adding the prefix cut gives $|\Cuts_a|\le\sigma/2+1\le\sigma$.

\ref{it:count-pieces} A run with $t$ bars makes $\sum_{j=1}^{t+1}|\Cuts_{j-1}|\,|\Cuts_j|\le(t+1)s^2$ recursive calls, where $s$ is the largest number of cuts offered at a bar. The two runs have $I$ bars in total, and $I+2=\lfloor n/K\rfloor+1\le r/70+1\le r$ because $r>434$. With $s\le\sigma$ this gives the bound $r\sigma^2$. With $s\le\ell+1\le8d$ and $d<n/434$ it gives
\[
 (I+2)(8d)^2\le\Bigl(\frac n{70d}+1\Bigr)64d^2<nd+64d^2<n^2 .\qedhere
\]
\end{proof}

\subsection{The recurrence}\label{sec:recurrence}
\begin{proposition}\label{prop:parity-time}
There is an absolute constant $p$ such that on every $\F$-free tournament $U$ with $n$ vertices, the procedure $\A$ runs in time $\mathcal{O}\bigl(n^p\,(d(U)+1)\bigr)$.
\end{proposition}
\begin{proof}
The \emph{local work} of a call is the time it spends outside its recursive calls on nonempty tournaments. For a call on $n\ge1$ vertices the local work is $\mathcal{O}(n^4)$. Indeed, all witness sets, the marked arcs, and the matching $M$ can be computed in time $\mathcal{O}(n^3)$. A short call scans $\mathcal{O}(n^2)$ witness sets and compares each with at most $\kappa$ sets. A long call examines at most $n$ pivots in total, compares the in-neighborhood of each with those of at most $\ell\le n$ kept pivots, and computes at most $n$ matchings $M_Q$, each in time $\mathcal{O}(n^2)$. By \cref{lem:counting}\ref{it:count-pieces} it then forms at most $n^2$ pieces and evaluates the recurrence~\eqref{eq:parity-recurrence} at most $n^2$ times. Let $c_0$ be a constant such that the local work is at most $c_0n^4$.

In a long call, \cref{lem:counting}\ref{it:count-pieces} bounds the number of recursive calls of the two runs by
\[
 r\sigma^2=\gamma r^{c}\qquad\text{with}\qquad\gamma=(h+1)^2(2e)^{2h+2},\quad c=4h+1 .
\]
Fix an integer $p\ge c$ so large that
\begin{equation}\label{eq:p}
 \kappa\Bigl(1-\frac1{868}\Bigr)^{p}\le\frac14
 \qquad\text{and}\qquad
 \gamma\cdot434^{c}\cdot2^{-p}\le\frac14 ,
\end{equation}
and let $\Phi(n,d)=4c_0\,n^p(d+1)$. We prove by induction on $n\ge1$ that $\A$ runs in time at most $\Phi(n,d(U))$ on every $\F$-free tournament $U$ with $n$ vertices. Note that $\Phi$ is nondecreasing in both arguments.

If $U$ is transitive, the running time is the local work, which is at most $c_0n^4\le\Phi(n,0)$. Let $U$ be cyclic, let $d=d(U)$ and $r=n/d$. All inputs of recursive calls are induced subtournaments of $U$; hence they are $\F$-free and have witness bound at most $d$ (\cref{obs:monotone}), and they have fewer than $n$ vertices by \cref{lem:feasible}. We bound the time of the recursive calls on nonempty tournaments by the induction hypothesis.
\begin{itemize}
\item \textit{The matching candidate.} By~\eqref{eq:halving} the witness bound $d'$ of $U-V(M)$ is an integer smaller than $d/2$, so $d'+1\le(d+1)/2$. This call takes time at most $\Phi(n,d')\le\frac12\Phi(n,d)$.
\item \textit{Witness candidates of a short call.} There are at most $\kappa$ of them by \cref{lem:counting}\ref{it:count-wit}. Each deletes a set $C$ with $|C|\ge d/2\ge n/868$ by~\ref{it:W-nonempty}, so its recursive call is on at most $(1-1/868)n$ vertices. By~\eqref{eq:p} these calls take time at most
\[
 \kappa\,\Phi\bigl((1-\tfrac1{868})n,d\bigr)=\kappa\Bigl(1-\frac1{868}\Bigr)^{p}\Phi(n,d)\le\frac14\Phi(n,d).
\]
\item \textit{Pieces of a long call.} There are at most $\gamma r^c$ recursive calls on pieces, each on at most $217d=(217/r)\,n$ vertices by \cref{lem:pieces}\ref{it:size}. Since $p\ge c$ and $r>434$, these calls take time at most
\[
 \gamma r^{c}\Bigl(\frac{217}{r}\Bigr)^{p}\Phi(n,d)=\gamma\cdot217^{p}\,r^{c-p}\,\Phi(n,d)\le\gamma\cdot434^{c}\cdot2^{-p}\,\Phi(n,d)\le\frac14\Phi(n,d)
\]
by~\eqref{eq:p}.
\end{itemize}
A call is either short or long, so its recursive calls take time at most $\frac34\Phi(n,d)$ in total. The local work is at most $c_0n^4\le\frac14\Phi(n,d)$. This completes the induction.
\end{proof}

\begin{remark}\label{rem:exponent}
With $h=255$, the choice $p=5\cdot 10^6$ satisfies both inequalities in~\eqref{eq:p}.
\end{remark}

We can now state the result for unweighted tournaments.

\begin{theorem}\label{thm:unweighted}
\Cref{alg:unweighted} runs in time polynomial in $|V(T)|$ and returns an FVS $F$ of the input tournament $T$ such that $|F|\le2|H|$ for every FVS $H$ of $T$.
\end{theorem}
\begin{proof}
Let $(F_0,U)$ be the result of the preprocessing. By \cref{lem:feasible,thm:approx}, $\A(U)$ is an FVS of $U$ with $|\A(U)|\le2|H'|$ for every FVS $H'$ of $U$. By \cref{prop:preprocess}, $F=F_0\cup\A(U)$ is an FVS of $T$ with $|F|\le2|H|$ for every FVS $H$ of $T$. The preprocessing takes polynomial time by \cref{prop:preprocess}, and since $U$ is $\F$-free, the procedure $\A$ takes polynomial time on $U$ by \cref{prop:parity-time}.
\end{proof}

\section{Nonnegative rational weights}\label{sec:weighted}
We reduce the weighted problem to the unweighted one by replacing vertices with copies. We choose a directed triangle whose minimum vertex weight $a$ is as large as possible and use $a$ to set the rounding scale. We try each vertex of the triangle in turn. At least one choice belongs to an optimum solution and has weight at least $a$, which suffices to absorb the rounding error. We cap the number of copies of each vertex so that the resulting tournaments have polynomial size in the number of input vertices.

For a tournament $T'$ and positive integers $q_u$, $u\in V(T')$, the \emph{blow-up} of $T'$ is the tournament obtained by replacing every vertex $u$ with a set $P_u$ of $q_u$ copies, where the copies in $P_u$ induce a transitive tournament and, for every arc $u\to u'$ of $T'$, every copy of $u$ beats every copy of $u'$.

\paragraph{The reduction.}
Let $(T,w)$ be the input. Put all vertices of weight zero into the solution and delete them from $T$; from now on all weights are positive. If $T$ is transitive, we are done. Otherwise let $n=|V(T)|$, and among all directed triangles of $T$ choose one, $\Delta$, that maximizes
\[
 a=\min_{x\in\Delta}w(x)>0 .
\]
Put $\gamma=a/(2n)$. For each of the three vertices $v\in\Delta$ do the following.
\begin{enumerate}[label=\textup{(\roman*)}]
\item Let $T_v$ be the blow-up of $T-v$ in which every vertex $u$ is replaced by
\[
 q_u=\min\bigl\{4n^2,\ \lceil w(u)/\gamma\rceil\bigr\}
\]
copies.
\item Run \cref{alg:unweighted} on $T_v$ and let $F_v$ be the FVS of $T_v$ that it returns.
\item Let $S_v=\{v\}\cup\{u\in V(T)\setminus\{v\}:P_u\subseteq F_v\}$.
\end{enumerate}
Return a set of minimum weight among $S_v$, $v\in\Delta$, together with the vertices of weight zero.

\begin{proposition}\label{prop:weighted}
The reduction returns an FVS of $T$ of weight at most $2\OPT(T,w)$, and it runs in time polynomial in $|V(T)|$ and the encoding length of $w$.
\end{proposition}
\begin{proof}
Vertices of weight zero do not contribute to the weight of any set, so we may assume that all weights are positive and that $T$ is cyclic.

\textit{Feasibility.} Let $v\in\Delta$ and suppose that $T-S_v$ contains a directed triangle. It avoids $v$, and each of its three vertices $u$ has a copy in $P_u\setminus F_v$. These three copies form a directed triangle of $T_v-F_v$, a contradiction. So every $S_v$ is an FVS of $T$.

\textit{Scale.} By the choice of $\Delta$, every directed triangle of $T$ contains a vertex of weight at most $a$. Hence the vertices of weight at most $a$ form an FVS, and its weight is at most $na$. Let $H$ be an FVS of $T$ of minimum weight and put $W=w(H)$; then $W\le na$. Since $H$ meets $\Delta$, we can fix a vertex $v\in H\cap\Delta$, and $w(v)\ge a$ by the definition of $a$. We show that $w(S_v)\le2W$ for this vertex $v$.

\textit{The unweighted solution is small.} Let $H_v$ be the set of all copies of the vertices of $H\setminus\{v\}$. Then $T_v-H_v$ is a blow-up of the transitive tournament $T-H$ and hence transitive, so $H_v$ is an FVS of $T_v$. Since $q_u\le w(u)/\gamma+1$ and $|H\setminus\{v\}|\le n$, \cref{thm:unweighted} gives
\begin{equation}\label{eq:Fv}
 |F_v|\le2|H_v|=2\sum_{u\in H\setminus\{v\}}q_u\le2\Bigl(\frac{W-w(v)}{\gamma}+n\Bigr).
\end{equation}
Using $W-w(v)\le na-a$ and $\gamma=a/(2n)$, the right-hand side is at most $2(2n(n-1)+n)=4n^2-2n<4n^2$.

\textit{Rounding back.} By the previous paragraph, no set $P_u$ with $4n^2$ copies is contained in $F_v$. Therefore every $u\in S_v\setminus\{v\}$ satisfies $q_u=\lceil w(u)/\gamma\rceil$, and so $w(u)\le\gamma q_u$. The sets $P_u$, $u\in S_v\setminus\{v\}$, are pairwise disjoint subsets of $F_v$. With~\eqref{eq:Fv} we get
\[
 w(S_v)\le w(v)+\gamma\sum_{u\in S_v\setminus\{v\}}q_u\le w(v)+\gamma|F_v|\le w(v)+2\bigl(W-w(v)\bigr)+2n\gamma=2W-w(v)+a\le2W ,
\]
where the last step uses $w(v)\ge a$. The reduction returns a set of weight at most $w(S_v)$.

\textit{Running time.} Finding $\Delta$ takes time $\mathcal{O}(n^3)$ by inspecting all triples. Each $T_v$ has at most $4n^2(n-1)$ vertices, and the numbers $q_u$ can be computed from the rational weights in time polynomial in their encoding length. By \cref{thm:unweighted}, each of the three runs of \cref{alg:unweighted} takes time polynomial in $n$.
\end{proof}

\begin{proof}[Proof of \cref{thm:main}]
\Cref{thm:unweighted} gives the deterministic polynomial-time algorithm for unweighted tournaments, with the guarantee $|F|\le2|H|$ for every FVS $H$. \Cref{prop:weighted} extends it to nonnegative rational weights.
\end{proof}

\begin{corollary}\label{cor:larger-classes}
On locally semicomplete digraphs and on quasi-transitive digraphs, {\sc Directed Feedback Vertex Set} with nonnegative rational vertex weights admits a deterministic polynomial-time $2$-approximation.
\end{corollary}
\begin{proof}
We use the local-ratio reduction
described by Modak~\cite[Section~2]{Mod26}. 
Let $D$ be semicomplete with residual weights $r\coloneqq w$. While a directed $2$-cycle $uv$ has both endpoints of positive residual weight, we subtract $\lambda\coloneqq\min\{r(u),r(v)\}$ from both. Each step makes at least one additional weight zero. Let $Z$ be the set of vertices of final residual weight zero. Then $D-Z$ is a tournament. We apply \cref{thm:main} to $(D-Z,r)$ and add $Z$ to the returned set to obtain an FVS $F$ of $D$.

For every FVS $H$ of $D$, its restriction $H\setminus Z$ is an FVS of $D-Z$, so $r(F)\le 2r(H)$. Each subtraction on a pair $uv$ contributes at most $2\lambda$ to $w(F)-r(F)$ and at least $\lambda$ to $w(H)-r(H)$, because $H$ meets the $2$-cycle $uv$. Summing gives $w(F)\le r(F)+2(w(H)-r(H))\le 2w(H)$.

For locally semicomplete and quasi-transitive digraphs, Modak~\cite[Sections~5 and~6]{Mod26} shows that the output has weight at most twice optimum whenever every semicomplete call satisfies its factor-two guarantee. Both algorithms make polynomially many such calls, and all other steps are deterministic and take polynomial time. Using the deterministic semicomplete routine once per call therefore gives the claimed guarantee for both classes.
\end{proof}

\section{Concluding remarks}\label{sec:conclusion}
We have shown that \textsc{Feedback Vertex Set in Tournaments} admits a deterministic polynomial-time $2$-approximation. The algorithm rests on two observations. First, a feedback vertex set that avoids both ends of an arc with many witnesses contains a large set that can be guessed approximately from few candidates, and the resulting saving pays for a limited amount of error elsewhere. Second, in the degree order of a tournament with witness bound $d$ every directed triangle spans $\mathcal{O}(d)$ positions, so two shifted families of cuts suffice to keep any fixed marked arc together with all of its witnesses.

The exponent of our running-time bound is very large (\cref{rem:exponent}). It is governed by the VC-dimension bound of \cref{lem:shatter} and by the constants of \cref{tab:parameters}, which we have not tried to optimize.
\begin{afterethopen}{Running time}
Can the same approximation guarantee be obtained with a small exponent?
\end{afterethopen}

\paragraph{AI-use disclosure.} ChatGPT suggested the initial idea for a deterministic factor-two approximation algorithm for Feedback Vertex Set in Tournaments. Inspired by this idea, the authors developed the algorithm presented in this paper. We used ChatGPT and Claude to help draft and revise the manuscript and to check parts of the mathematical arguments. The authors take responsibility for the proofs and the final text.

\bibliographystyle{alpha}
\begingroup\small
\bibliography{tfvs-references}
\endgroup
\end{document}